\documentclass[11pt,twoside,a4paper,cmspaper,final,collab]{cms-tdr}
\def\svnVersion{9efb5e9-D}\def\svnDate{2026/12/09}\def\cmsCernNoTag{CERN-EP-2026-254}\def\cmsCernDate{\today}\def\cmsMessage{Submitted to the Journal of High Energy Physics}
\begin{document}\cmsNoteHeader{TOP-24-017}

\providecommand{\cmsTable}[2][1]{\resizebox{#1\textwidth}{!}{#2}}

\newcommand{\fourTopCrossSec}{\ensuremath{16\pmasym{+14}{-12}\stat\pmasym{+12}{-8}\syst\fb}\xspace}
\newcommand{\ttttCrossSecTotal}{\ensuremath{16\pmasym{+18}{-15}\fb}\xspace}
\newcommand{\sigExpected}{\ensuremath{1.0}\xspace}
\newcommand{\sigObs}{\ensuremath{1.1}\xspace}
\newcommand{\limitExp}{\ensuremath{830}\xspace}
\newcommand{\limitObs}{\ensuremath{830}\xspace}

\newcommand{\tttt}{\ensuremath{\ttbar\ttbar}\xspace}
\newcommand{\ttjets}{\ensuremath{\ttbar\text{+jets}}\xspace}
\newcommand{\ttbb}{\ensuremath{\ttbar\bbbar}\xspace}
\newcommand{\ttt}{\ensuremath{\PQt\PQt\PQt}\xspace}
\newcommand{\ttZ}{\ensuremath{\ttbar\PZ}\xspace}
\newcommand{\ttW}{\ensuremath{\ttbar\PW}\xspace}
\newcommand{\ttH}{\ensuremath{\ttbar\PH}\xspace}
\newcommand{\ttX}{\ensuremath{\ttbar\PX}\xspace}
\newcommand{\WW}{\ensuremath{\PW\PW}\xspace}
\newcommand{\WZ}{\ensuremath{\PW\PZ}\xspace}
\newcommand{\ZZ}{\ensuremath{\PZ\PZ}\xspace}
\newcommand{\Zjets}{\ensuremath{\PZ\text{+jets}}\xspace}
\newcommand{\Wjets}{\ensuremath{\PW\text{+jets}}\xspace}
\newcommand{\tZq}{\ensuremath{\PQt\PZ\PQq}\xspace}
\newcommand{\ttgamma}{\ensuremath{\ttbar\PGg}\xspace}

\newcommand{\PU}{\HepParticle{U}{}{}\xspace}
\newcommand{\VLLL}{\HepParticle{L}{}{}\xspace}
\newcommand{\VLLE}{\HepParticle{E}{}{}\xspace}
\newcommand{\VLLN}{\HepParticle{N}{}{}\xspace}

\newcommand{\fb}{\unit{fb}}
\newcommand{\pb}{\unit{pb}}

\newcommand{\pmasym}[2]{\ensuremath{\,^{#1}_{#2}}}
\newcommand{\xsecpred}{\ensuremath{13.4\pmasym{+1.0}{-1.8}\fb}\xspace}
\newcommand{\sqrts}{\ensuremath{\sqrt{s}=13\TeV}\xspace}
\newcommand{\pp}{\ensuremath{\Pp\Pp}\xspace}
\newcommand{\xsecmeas}{\ensuremath{17.7\pmasym{+3.7}{-3.5}\stat\pmasym{+2.3}{-1.9}\syst\fb}\xspace}
\newcommand{\TAU}{\ensuremath{\PGt_{\text{h}}}\xspace}
\newcommand{\ta}{\ensuremath{\PGt}\xspace}
\newcommand{\sigeta}{\ensuremath{\eta}\xspace}
\newcommand{\HTmiss}{\ensuremath{H_{\mathrm{T}}^{\text{miss}}}\xspace}
\newcommand{\DeepJet}{\ensuremath{\textsc{DeepJet}}\xspace}
\newcommand{\PQj}{{\HepParticle{j}{}{}}\xspace}
\newcommand{\Njets}{\ensuremath{N_{\PQj}}\xspace}
\newcommand{\Nbjets}{\ensuremath{N_{\PQb}}\xspace}
\newcommand{\sixjet}{\ensuremath{\pt^{\text{6th \smash{j}et}}}\xspace}
\newcommand{\Ntau}{\ensuremath{N_{\TAU}}\xspace}
\newcommand{\Nl}{\ensuremath{N_{\text{\Pell}}}\xspace}
\newcommand{\abseta}{\ensuremath{\abs{\sigeta}}\xspace}
\newcommand{\Deta}{\ensuremath{\Delta\sigeta}\xspace}
\newcommand{\Dphi}{\ensuremath{\Delta\phi}\xspace}
\newcommand{\mt}{\ensuremath{m_{\mathrm{T}}}\xspace}
\newcommand{\mtt}{\ensuremath{m_{\mathrm{T2}}}\xspace}

\newcommand{\likeli}{\ensuremath{L}\xspace}
\newcommand{\sigstr}{\ensuremath{r}\xspace}
\newcommand{\sigstrHat}{\ensuremath{\widehat{\sigstr}}\xspace}
\newcommand{\nuisan}{\ensuremath{\theta}\xspace}
\newcommand{\nuisanHat}{\ensuremath{\widehat{\nuisan}}\xspace}
\newcommand{\nuisanHatR}{\ensuremath{\nuisanHat_{\sigstr}}\xspace}
\newcommand{\testst}{\ensuremath{q(\sigstr)}\xspace}

\newcommand{\ttwpred}{\ensuremath{722\pm74\fb}\xspace}
\newcommand{\ttzpred}{\ensuremath{859\pm80\fb}\xspace}

\newcommand{\otauol}{\ensuremath{1\TAU1\Pell}\xspace}
\newcommand{\otauzl}{\ensuremath{1\TAU0\Pell}\xspace}
\newcommand{\otautl}{\ensuremath{1\TAU2\Pell}\xspace}
\newcommand{\otauzlMR}{\ensuremath{1\TAU0\Pell \text{MR}}\xspace}
\newcommand{\otauzlVR}{\ensuremath{1\TAU0\Pell \text{VR}}\xspace}
\newcommand{\otauzlSR}{\ensuremath{1\TAU0\Pell \text{SR}}\xspace}
\newcommand{\otauolSR}{\ensuremath{1\TAU1\Pell \text{SR}}\xspace}
\newcommand{\otauolCR}{\ensuremath{1\TAU1\Pell \text{CR1}}\xspace}
\newcommand{\otautlSR}{\ensuremath{1\TAU2\Pell \text{SR}}\xspace}
\newcommand{\otautlCR}{\ensuremath{1\TAU2\Pell \text{CR2}}\xspace}

\cmsNoteHeader{TOP-24-017}
\title{Study of four top quark production and search for vector-like leptons in final states with hadronically decaying tau leptons at \texorpdfstring{\sqrts}{sqrt(s) = 13 TeV}}

\date{\today}

\abstract{The first study of the production of four top quarks in final states with hadronically decaying tau leptons (\TAU) is presented, using proton-proton collision data collected by the CMS experiment at a center-of-mass energy of 13\TeV during 2016--2018 at the LHC. This data set corresponds to an integrated luminosity of 138\fbinv. Tau lepton final states provide sensitivity to scenarios beyond the standard model with enhanced third-generation couplings and complement established multilepton searches. The analysis is divided into subchannels with one \TAU and zero, one, or two additional electrons or muons to optimize sensitivity. Combining the three channels, the production cross section of four top quarks is measured to be \ttttCrossSecTotal, with an observed (expected) significance of \sigObs (\sigExpected) standard deviations with respect to the background-only hypothesis. The same final states are used to search for vector-like leptons decaying via a virtual vector leptoquark, as predicted by the 4321 model, an ultraviolet-complete extension of the standard model. No significant excess of data over the standard model background predictions is observed. A lower limit of $\limitObs\GeV$ is set at 95\% confidence level on the vector-like lepton mass, providing the first constraints from final states containing electrons or muons.}

\hypersetup{%
pdfauthor={CMS Collaboration},%
pdftitle={Study of four top quark production and search for vector-like leptons in final states with hadronically decaying tau leptons at sqrt{s}=13 TeV},
pdfsubject={CMS},%
pdfkeywords={CMS, four tops}}

\maketitle

\section{Introduction}
\label{sec:introduction}

\begin{figure}[!ht]
\centering
\includegraphics[width=0.24\textwidth]{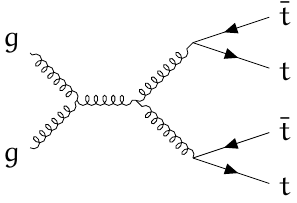}%
\hspace{0.05\textwidth}%
\includegraphics[width=0.24\textwidth]{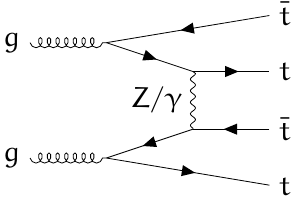}%
\hspace{0.05\textwidth}%
\includegraphics[width=0.24\textwidth]{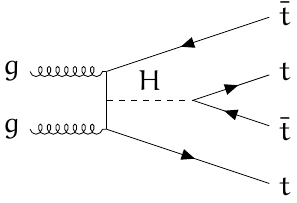}%
\caption{%
    Examples of leading-order Feynman diagrams contributing to \tttt production.
    The first diagram (left) involves only the strong interaction.
    The other two diagrams involve both strong and EW interactions with the exchange of a virtual \PZ boson or photon (middle), or a virtual Higgs boson (right).
}
\label{fig:feynman}
\end{figure}

Since the observation of the production of four top quarks (\tttt) by the ATLAS~\cite{ATLAS:2023} and CMS~\cite{CMS:2023} Collaborations,
there has been growing interest in gaining a deeper understanding of
the process, the heaviest final state by particle mass observed at the CERN LHC.
Four top quark production is predicted in the standard model (SM), and its cross section is sensitive to a broad range of physics within and beyond the SM (BSM).
The production proceeds predominantly via the strong interaction in the SM~\cite{Bevilacqua:2012em, EXT:MG5aMCatNLO-2014, Maltoni:2015ena}, providing a stringent test of quantum chromodynamics (QCD) in the high-energy regime.
The \tttt process also receives nonnegligible contributions from electroweak (EW) vertices~\cite{Frederix:2017wme, Jezo:2021smh, vanBeekveld:2022hty}.
Among these, diagrams involving the exchange of a virtual Higgs boson (\PH) provide sensitivity to the top quark Yukawa coupling~\cite{Cao:2016wib, Cao:2019ygh}, complementing studies of Higgs boson production in association with a top quark pair (\ttbar)~\cite{CMS:HIG-19-008} and \ttbar cross section measurements~\cite{CMS:TOP-17-004, CMS:TOP-19-008}.
Representative leading-order (LO) Feynman diagrams illustrating these production mechanisms are shown in Fig.~\ref{fig:feynman}.
The \tttt process is also a probe for new physics, such as the production of gluino pairs in supersymmetric theories~\cite{Nilles:1983ge,Farrar:1978xj}, the production of scalar-gluon pairs~\cite{Plehn:2008ae,Calvet:2012rk}, the associated production of a heavy scalar or pseudoscalar boson with a top quark pair in two-Higgs-doublet models~\cite{Dicus:1994bm,Craig:2015jba,Craig:2016ygr}, and models with top quark compositeness~\cite{PhysRevD.78.074026}, all of which predict an enhanced \tttt cross section compared with that of the SM.
The SM \tttt production cross section is predicted to be \xsecpred at \sqrts, at next-to-leading order (NLO) in QCD including EW corrections and absolute-mass threshold resummation~\cite{vanBeekveld:2022hty}, where the uncertainty is the quadrature sum of the scale and parton distribution function (PDF) uncertainties. A more recent calculation resumming soft-gluon logarithms at the invariant-mass threshold of the \tttt system, rather than at the absolute production threshold, yields $10.4\pmasym{+2.5}{-2.2}\fb$ (scale uncertainty only)~\cite{vanBeekveld:2025inv}.

\begin{figure}[!ht]
    \centering
    \includegraphics[width=.47\textwidth]{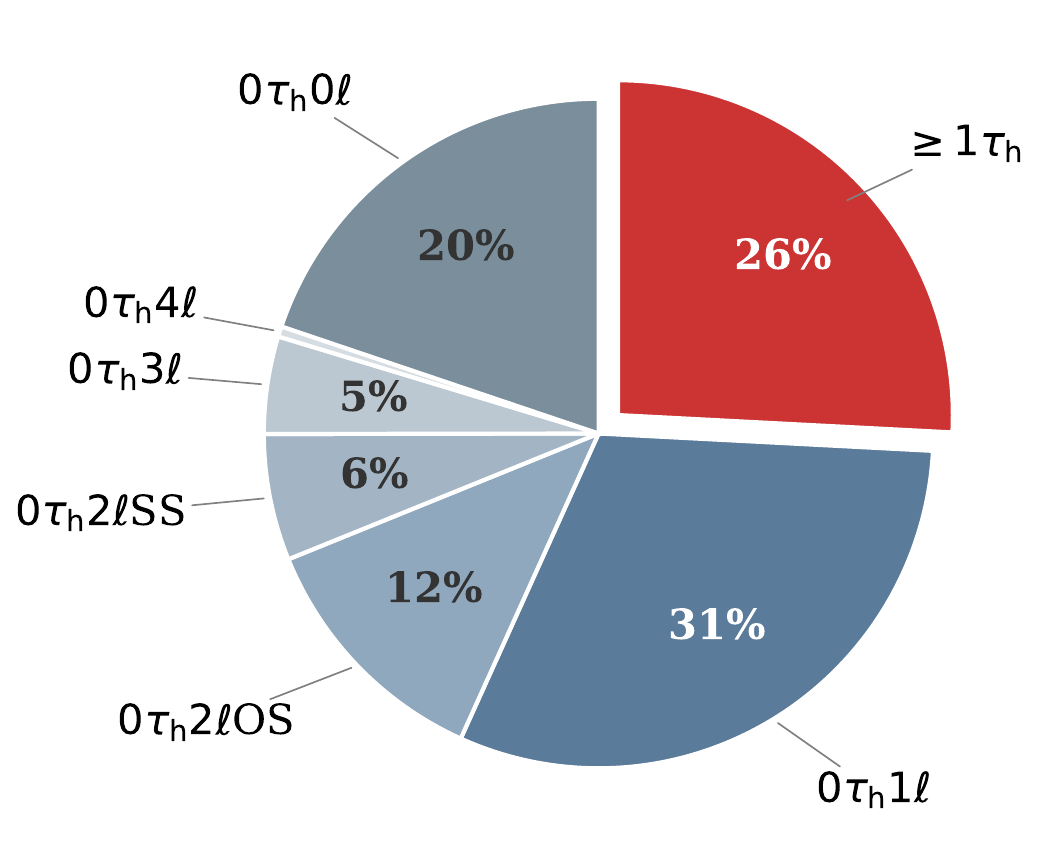}
    \hfill
    \includegraphics[width=.44\textwidth]{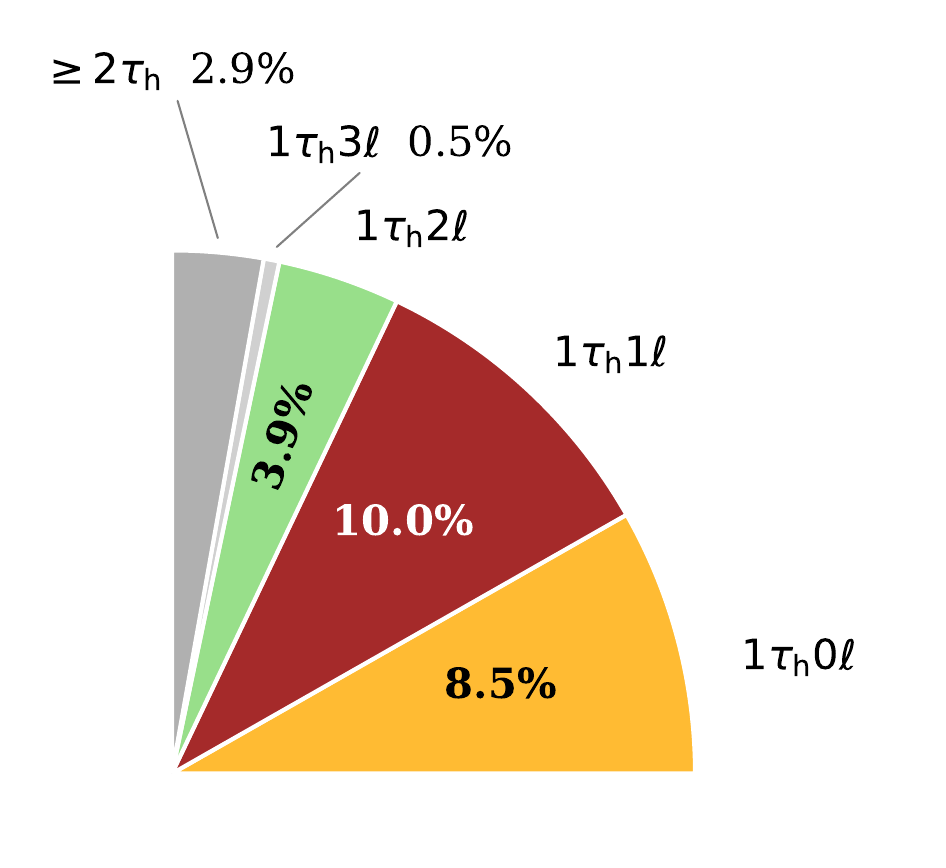}
    \caption{Branching fractions for the decay channels of \tttt: the left panel shows the branching fractions of the four top quark decays, and the right panel shows the branching fractions of the tau-enriched final states.
     The decay channels are characterized by the decay modes of individual top quarks and the charge of the resulting leptons in the final state. For instance, \otauzl indicates that one top quark decay chain contains a \TAU, zero top quarks decay into lepton+jets, and three top quarks decay hadronically. Conversely, $0\TAU2\Pell$SS signifies that two top quarks decay to lepton+jets, with same-sign leptons, whereas the other two top quarks decay hadronically.}
    \label{fig:channelsPie}
\end{figure}

The \tttt process has been extensively studied by the ATLAS~\cite{ATLAS:2018alq, ATLAS:2018kxv, ATLAS:2020hpj, ATLAS:2021kqb, ATLAS:2023} and CMS~\cite{CMS:SUS-16-035, CMS:TOP-17-009, CMS:TOP-17-019, CMS:TOP-18-003, CMS:TOP-21-005, CMS:2023, CMS:TOP-24-008} Collaborations using proton-proton (\pp) collision data recorded between 2015 and 2018 in all final states, except those containing hadronically decaying tau leptons (\TAU)~\cite{Blekman:2022jag}.
Since the top quark decays almost exclusively to a \PW boson and a \PQb quark ($\PQt \to \PQb\PW$), the \tttt decay channels can be categorized based on the subsequent \PW boson decay: leptonically (via electrons or muons, including leptonically decaying tau leptons), to hadrons, or to \TAU, as shown in the left panel of Fig.~\ref{fig:channelsPie}.
In this paper,
``leptons'' refers to electrons and muons; tau leptons are always named explicitly.
Among the final states, the two same-sign lepton (2LSS) and three or more lepton (3L) channels are the most sensitive (together denoted as 2LSS/3L),
in which the ATLAS and CMS Collaborations have measured \tttt production with the observed (expected) significances of 6.1 (4.3)~\cite{ATLAS:2023} and 5.6 (4.9)~\cite{CMS:2023} standard deviations (SDs), respectively. The \tttt cross section is measured to be \xsecmeas by CMS and $22.5\pmasym{+6.6}{-5.5}\fb$ by ATLAS in the 2LSS/3L channel. Both measurements show some positive deviation from the SM prediction of \xsecpred, with the ATLAS result 1.7 SDs higher than the SM prediction.
Besides the 2LSS/3L channel,
which accounts for 11\% of the total \tttt branching fraction,
ATLAS and CMS have also searched for \tttt production in the single-lepton (SL) and opposite-sign dilepton (2LOS) channels (together denoted as SL/2LOS), with CMS additionally exploring the fully hadronic (FH) channel. In the SL/2LOS channel, the observed (expected) significance is 1.9 (1.0) SDs from ATLAS~\cite{ATLAS:2021kqb}, and 1.4 (1.2) and 1.5 (0.8) SDs in the SL and 2LOS channels, respectively, from CMS~\cite{CMS:TOP-21-005}. The CMS result in the FH channel is 2.5 (0.4) SDs.
 All measurements from these final states show a positive deviation from the SM-only scenario, which is intriguing given that many BSM theoretical models predict an enhanced \tttt cross section.

To further investigate this pattern
and to enhance measurement precision, the next steps are to accumulate more data or to extend the coverage to a broader phase space.
This analysis pursues the latter, using the same \pp collision data set at \sqrts recorded by CMS during 2016--2018, corresponding to an integrated luminosity of 138\fbinv, to study the previously unexplored \TAU channel, where at least one top quark decay chain contains a hadronically decaying tau lepton.
The \TAU final state accounts for 26\% of the total \tttt decay branching fraction ($\mathcal{B}$) as shown in the left panel of Fig.~\ref{fig:channelsPie}, and it requires further categorization into sub-channels based on lepton and \TAU configurations to optimize the sensitivity. This study focuses on the channels with one \TAU and zero, one, or two leptons (\otauzl, \otauol, and \otautl), whose branching fractions are shown in the right panel of Fig.~\ref{fig:channelsPie}. These three channels provide the highest expected sensitivity among the tau-enriched final states.

This paper also presents a search in the 4321 vector-like lepton (VLL) BSM scenario~\cite{4321_model,benchmark,threeSite_PS,nonuniversal4321} in the same \TAU final states,
where the predicted VLL decay topology closely overlaps with the \tttt phase space.
The 4321 model is motivated by the observed anomalies in lepton universality tests, particularly the deviations in the flavor-changing ratios
$R(\PD^{(*)}) \equiv \mathcal{B}(\PB \to \PD^{(*)} \PGt \PGn)/\mathcal{B}(\PB \to \PD^{(*)} \Pell \PGn)$, where $\Pell = \PGm$ or $\Pe$, which exceed the SM predictions~\cite{BaBar:2012obs,BaBar:2013mob, Aaij:2015yra, Belle:2015qfa, Belle:2016dyj, LHCb:2017rln, Belle:2017ilt, Aaij:2017uff, Belle:2019rba}.
 It represents an ultraviolet-complete model that extends the SM gauge symmetry to a larger $\text{SU(4)}\times \text{SU(3)}' \times \text{SU(2)}_{L} \times \text{U(1)}'$ group. Among the new particles predicted by this model, this analysis focuses on the lightest VLLs, whose sub-\TeVns masses~\cite{benchmark,4321footprints}
place them within reach of the LHC.

\begin{figure}[ht!]
    \centering
    \includegraphics[width=\textwidth]{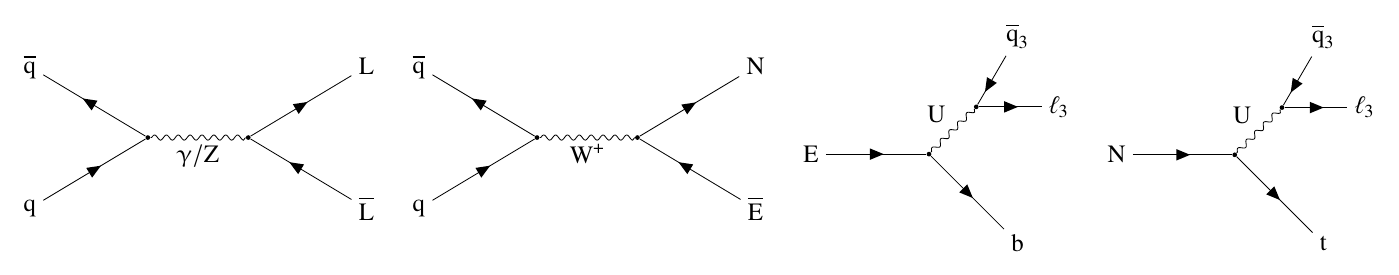}
    \caption{Examples of Feynman diagrams for VLL pair production and decay. The two diagrams on the left show EW pair production of VLLs through $s$-channel $\PZ/\PGg$ and \PW bosons, where \VLLL represents either the neutral component \VLLN or the charged component \VLLE of the VLL doublet. The two diagrams on the right illustrate the VLL decay process, mediated by a virtual vector leptoquark \PU, which proceeds primarily to third-generation leptons and quarks.}
    \label{fig:feynman_diagrams}
\end{figure}

According to the 4321 model, the VLL is produced in pairs via EW interactions through couplings to \PW and $\PZ/\PGg$ bosons or through interactions with a new \PZpr boson. Depending on the charges of the two VLLs, the pairs are categorized into $\VLLE\VLLE$ (both charged), $\VLLN\VLLN$ (both neutral), and $\VLLE\VLLN$ (mixed) types. This paper considers only the EW production mechanism, as illustrated in the Feynman diagrams in Fig.~\ref{fig:feynman_diagrams} (diagrams on the left).
As massive and unstable particles, the VLLs decay via virtual vector leptoquark (\PU) exchange, predominantly into third-generation fermions: two quarks and a tau lepton or a tau neutrino, as depicted in Fig.~\ref{fig:feynman_diagrams} (diagrams on the right). Decays to second- and first-generation fermions are suppressed by one to two orders of magnitude.
Consequently, only the couplings to third-generation fermions are considered for the VLL decay process.

The CMS Collaboration has searched for VLL pairs in the 4321 model in the all-hadronic channel using \pp collision data collected at \sqrts in 2017 and 2018 with an integrated luminosity of 96.5\fbinv~\cite{VLL_4321_hadronic}.
The all-hadronic analysis studies decay modes that involve zero, one, and two \TAU, with the requirement of no leptons.
A mild excess is observed across the probed mass range of 500--1050\GeV, and as a result no lower limit on the VLL mass is set.
At the mass point of 600\GeV, the local excess corresponds to 2.8 SDs when compared with the SM hypothesis.
More recently, the ATLAS Collaboration has performed a search for VLL pair production in the 4321 model using the 2015--2018 data set, corresponding to an integrated luminosity of 140\fbinv~\cite{ATLAS:2025vll}. The ATLAS analysis also targets hadronic final states with at least one \TAU and at least three \PQb-tagged jets, with a veto on electrons and muons. No significant excess above the SM prediction is observed, and a lower limit of 910\GeV is set on the VLL mass, with an expected limit of 970\GeV.

\begin{table}[!ph]
    \centering
    \topcaption{Decay modes of VLL pairs and the resulting final-state particles in the \otauzl, \otauol, and \otautl channels. Each VLL decays via an off-shell vector leptoquark \PU: $\VLLE \to \PQb(\PQb\PGt)$ or $\PQb(\PQt\PGnGt)$ and $\VLLN \to \PQt(\PQb\PGt)$ or $\PQt(\PQt\PGnGt)$, where the decay products in parentheses originate from the \PU decays. No distinction is made between particles and antiparticles. In the final-state column, \PQb denotes bottom quarks, \PQq denotes quarks from hadronic \PW boson decays, \PGnGt denotes tau neutrinos (from the leptoquark or \PW boson decay), and $\PGn_{\Pell}$ denotes electron or muon neutrinos.
    }
    \begin{tabular}{l l l}
        Channel & VLL decay mode & Final state \\
        \hline
     \otauzl & $\VLLE \VLLE \to \PQb(\PQt \PGnGt)\PQb(\PQt \PGnGt)$
             & $\PGt + 0\Pell + 4\PQb + 2\PQq + 3\PGn_{\PGt} + 0\PGn_{\Pell}$ \\
           & $\VLLE \VLLE \to \PQb(\PQt \PGnGt)\PQb(\PQb\PGt)$
             & $\PGt + 0\Pell + 4\PQb + 2\PQq + 1\PGn_{\PGt} + 0\PGn_{\Pell}$ \\
           & $\VLLE \VLLN \to \PQb(\PQt \PGnGt)\PQt(\PQt \PGnGt)$
             & $\PGt + 0\Pell + 4\PQb + 4\PQq + 3\PGn_{\PGt} + 0\PGn_{\Pell}$ \\
           & $\VLLE \VLLN \to \PQb(\PQt \PGnGt)\PQt(\PQb\PGt)$
             & $\PGt + 0\Pell + 4\PQb + 4\PQq + 1\PGn_{\PGt} + 0\PGn_{\Pell}$ \\
           & $\VLLE \VLLN \to \PQb(\PQb\PGt)\PQt(\PQt \PGnGt)$
             & $\PGt + 0\Pell + 4\PQb + 4\PQq + 1\PGn_{\PGt} + 0\PGn_{\Pell}$ \\
           & $\VLLN \VLLN \to \PQt(\PQt \PGnGt)\PQt(\PQt \PGnGt)$
             & $\PGt + 0\Pell + 4\PQb + 6\PQq + 3\PGn_{\PGt} + 0\PGn_{\Pell}$ \\
           & $\VLLN \VLLN \to \PQt(\PQt \PGnGt)\PQt(\PQb\PGt)$
             & $\PGt + 0\Pell + 4\PQb + 6\PQq + 1\PGn_{\PGt} + 0\PGn_{\Pell}$ \\[4pt]
        \otauol & $\VLLE \VLLE \to \PQb(\PQt \PGnGt)\PQb(\PQt \PGnGt)$
               & $\PGt + 1\Pell + 4\PQb + 0\PQq + 3\PGn_{\PGt} + 1\PGn_{\Pell}$ \\
              & $\VLLE \VLLE \to \PQb(\PQb\PGt)\PQb(\PQt \PGnGt)$
               & $\PGt + 1\Pell + 4\PQb + 0\PQq + 1\PGn_{\PGt} + 1\PGn_{\Pell}$ \\
              & $\VLLE \VLLN \to \PQb(\PQt \PGnGt)\PQt(\PQt \PGnGt)$
               & $\PGt + 1\Pell + 4\PQb + 2\PQq + 3\PGn_{\PGt} + 1\PGn_{\Pell}$ \\
              & $\VLLE \VLLN \to \PQb(\PQt \PGnGt)\PQt(\PQb\PGt)$
               & $\PGt + 1\Pell + 4\PQb + 2\PQq + 1\PGn_{\PGt} + 1\PGn_{\Pell}$ \\
              & $\VLLE \VLLN \to \PQb(\PQb\PGt)\PQt(\PQt \PGnGt)$
               & $\PGt + 1\Pell + 4\PQb + 2\PQq + 1\PGn_{\PGt} + 1\PGn_{\Pell}$ \\
              & $\VLLN \VLLN \to \PQt(\PQt \PGnGt)\PQt(\PQt \PGnGt)$
               & $\PGt + 1\Pell + 4\PQb + 4\PQq + 3\PGn_{\PGt} + 1\PGn_{\Pell}$ \\
              & $\VLLN \VLLN \to \PQt(\PQb\PGt)\PQt(\PQt \PGnGt)$
               & $\PGt + 1\Pell + 4\PQb + 4\PQq + 1\PGn_{\PGt} + 1\PGn_{\Pell}$ \\[4pt]
     \otautl  & $\VLLE \VLLN \to \PQb(\PQt \PGnGt)\PQt(\PQt \PGnGt)$
               & $\PGt + 2\Pell + 4\PQb + 0\PQq + 3\PGn_{\PGt} + 2\PGn_{\Pell}$ \\
            & $\VLLE \VLLN \to \PQb(\PQt \PGnGt)\PQt(\PQb\PGt)$
               & $\PGt + 2\Pell + 4\PQb + 0\PQq + 1\PGn_{\PGt} + 2\PGn_{\Pell}$ \\
            & $\VLLE \VLLN \to \PQb(\PQb\PGt)\PQt(\PQt \PGnGt)$
               & $\PGt + 2\Pell + 4\PQb + 0\PQq + 1\PGn_{\PGt} + 2\PGn_{\Pell}$ \\
            & $\VLLN \VLLN \to \PQt(\PQt \PGnGt)\PQt(\PQt \PGnGt)$
               & $\PGt + 2\Pell + 4\PQb + 2\PQq + 3\PGn_{\PGt} + 2\PGn_{\Pell}$ \\
            & $\VLLN \VLLN \to \PQt(\PQb\PGt)\PQt(\PQt \PGnGt)$
               & $\PGt + 2\Pell + 4\PQb + 2\PQq + 1\PGn_{\PGt} + 2\PGn_{\Pell}$ \\
    \end{tabular}
    \label{tab:VLLdecay}
\end{table}

If the 2.8 SD excess observed in the CMS all-hadronic search~\cite{VLL_4321_hadronic} originated from VLL pair production, a corresponding signal would also be expected in final states containing electrons or muons. In the 4321 model, VLL pairs predominantly decay to third-generation leptons and quarks, producing final states with \TAU and four \PQb quarks. This decay topology closely overlaps with the \tttt \TAU phase space, as shown in Table~\ref{tab:VLLdecay}. The present study uses the 2016--2018 data set to search for VLLs in the 4321 model in the \otauzl, \otauol, and \otautl channels, defined identically to the \tttt analysis, but with a dedicated machine-learning strategy. The \otauol and \otautl channels are orthogonal to both the CMS all-hadronic search~\cite{VLL_4321_hadronic} and the ATLAS search~\cite{ATLAS:2025vll}, probing VLL production in final states containing electrons or muons for the first time. The \otauzl channel, which is a subsample of the previous all-hadronic analysis containing one \TAU, is included to maximize the overall sensitivity.

This paper is organized as follows. Section~\ref{sec:detector} briefly describes the CMS detector and the event reconstruction. The data samples and trigger requirements are presented in Section~\ref{sec:data}, followed by a description of the simulated samples in Section~\ref{sec:mc}. The selection of electrons, muons, and \TAU is detailed in Section~\ref{sec:objects}. Section~\ref{sec:strategy} introduces the event categorization and the analysis strategy, and Section~\ref{sec:background} describes the background estimation. The systematic uncertainties are discussed in Section~\ref{sec:syst}, and the results of the \tttt measurement and the VLL search are presented in Section~\ref{sec:results}. Finally, Section~\ref{sec:summary} summarizes the analysis. Tabulated results are provided in the HEPData record for this analysis~\cite{hepdata}.

\section{The CMS detector and event reconstruction}
\label{sec:detector}

The central feature of the CMS apparatus is a superconducting solenoid of 6\unit{m} internal diameter, providing a magnetic field of 3.8\unit{T}.
Within the solenoid volume are a silicon pixel and strip tracker, a lead tungstate crystal electromagnetic calorimeter (ECAL), and a brass and scintillator hadron calorimeter, each composed of a barrel and two endcap sections.
Forward calorimeters extend the pseudorapidity (\sigeta) coverage provided by the barrel and endcap detectors.
Muons are measured in gas-ionization detectors embedded in the steel flux-return yoke outside the solenoid.
A more detailed description of the CMS detector, together with a definition of the coordinate system used and the relevant kinematic variables, can be found in Refs.~\cite{CMS:Detector-2008,CMS:Detector-2024}.

Events of interest are selected using a two-tiered trigger system.
The first level, composed of custom hardware processors, uses information from the calorimeters and muon detectors to select events at a rate of around 100\unit{kHz} within a fixed latency of about 4\mus~\cite{CMS:TRG-17-001}.
The second level, known as the high-level trigger (HLT), consists of a farm of processors running a version of the full event reconstruction software optimized for fast processing, and reduces the event rate to a few kHz before data storage~\cite{CMS:TRG-12-001,CMS:TRG-19-001}.

A global particle-flow (PF) algorithm~\cite{CMS:PRF-14-001} is used to reconstruct and identify individual particles in an event, with an optimized combination of information from the various elements of the CMS detector.
The primary vertex (PV) is taken to be the vertex corresponding to the hardest scattering in the event, as described in Section~9.4.1 of Ref.~\cite{CMS:TDR-15-02}.
The energy of photons is obtained from the ECAL measurement.
The energy of electrons is obtained from a combination of the electron momentum at the PV as determined by the tracker, the energy of the corresponding ECAL cluster, and the energy sum of all bremsstrahlung photons spatially compatible with originating from the electron track.
The energy of muons is obtained from the curvature of the corresponding track.
The energy of charged hadrons is determined from a combination of their momentum measured in the tracker and the matching calorimeter energy deposits, corrected for the response function of the calorimeters to hadronic showers.
Finally, the energy of neutral hadrons is obtained from the corresponding corrected calorimeter energies.
Hadronically decaying tau leptons are reconstructed from PF candidates using the hadrons-plus-strips algorithm~\cite{CMS-PAPERS-TAU-16-003}; further details of the \TAU selection used in this analysis are given in Section~\ref{sec:objects}.

Hadronic jets are clustered from the PF objects using the infrared- and collinear-safe anti-\kt algorithm~\cite{EXT:AK-2008, EXT:FastJet-2012} with a distance parameter of 0.4.
Jet momentum is determined as the vector sum of all PF object momenta in the jet, and is found from simulation to be, on average, within 5--10\% of the true momentum over the entire transverse momentum  (\pt) spectrum and detector acceptance.
Additional \pp interactions within the same or nearby bunch crossings (pileup) can contribute additional tracks and calorimetric energy depositions, increasing the apparent jet momentum~\cite{Sirunyan:2020}.
To mitigate this effect, charged PF objects identified to be originating from pileup vertices are discarded and an offset correction is applied to correct for remaining contributions.
Jet energy corrections are derived from simulation studies, so that the average measured energy of jets becomes identical to that of particle-level jets.
In situ measurements of the momentum balance in dijet, photon+jet, \PZ{+}jet, and multijet events are used to determine any residual differences between the jet energy scale (JES) in data and simulation, and appropriate corrections are made.
The jet energy resolution (JER) amounts typically to 15--20\% at 30\GeV, 10\% at 100\GeV, and 5\% at 1\TeV.
A smearing procedure is applied to match the JER in simulation to data~\cite{CMS:JME-13-004}.
Additional selection criteria are applied to each jet to remove jets potentially dominated by instrumental effects or reconstruction failures.
Jets are retained for further analysis if they have $\pt>25\GeV$ and $\abseta<2.4$, and are separated by $\DR=\sqrt{\smash[b]{(\Deta)^2+(\Dphi)^2}}>0.4$ from any identified lepton, where \Deta and \Dphi are the \sigeta and azimuthal angle differences between the jet and lepton directions.

The missing transverse momentum vector \ptvecmiss is computed as the negative vector sum of the \ptvec of all the PF objects in an event, including unclustered momenta from the PF objects not associated with any reconstructed lepton, photon, or jet~\cite{CMS:JME-17-001}.
Its magnitude is denoted as \ptmiss.
The \ptvecmiss is modified to account for corrections to the energy of the reconstructed jets in the event.
Anomalous high-\ptmiss events can be due to a variety of reconstruction failures, detector malfunctions, or noncollision backgrounds.
Such events are rejected by event filters that identify more than 85--90\% of the spurious high-\ptmiss events with a mistagging rate less than 0.1\%~\cite{CMS:JME-17-001}.

Jets originating from \PQb quarks are identified with the \DeepJet algorithm~\cite{CMS:BTV-16-002, EXT:DeepJet-2020, CMS:DP-2023-005}, with three defined working points (WPs) labeled ``loose'', ``medium'', and ``tight''.
The loose WP has an efficiency for \PQb quark jet selection of about 90\%, and a misidentification rate of 49\% for \PQc quark jets and 18\% for light-quark and gluon jets (evaluated together and referred to as ``light jets'' in the following).
Similarly, the \PQb quark jet efficiency and the misidentification rates for \PQc quark and light jets are about 76, 17, and 3\% for the medium WP, and 59, 3, and 0.3\% for the tight WP, respectively.
Compared to the \textsc{DeepCSV} algorithm used in Ref.~\cite{CMS:TOP-18-003}, the \PQb quark jet-selection efficiency is 5--25\% higher with the \DeepJet algorithm at the same light-jet misidentification rate~\cite{CMS:DP-2023-005}.
Unless specified otherwise, the term ``\PQb jets'' is used to refer to jets that pass the medium WP requirements.
In this analysis, \DeepJet information is used differently across various channels. In the  \otauol and \otautl channels, only the medium and tight WP information is employed, whereas the entire shape of the \DeepJet score is incorporated in the  \otauzl channel. Throughout this paper, jets are ordered in decreasing \pt, so that the $n$th jet denotes the jet with the $n$th-highest \pt; the medium and tight \PQb jet collections are ordered in the same way.

\section{Data samples and trigger requirements}
\label{sec:data}

This analysis uses \pp collision data recorded at the LHC during 2016--2018 at \sqrts, corresponding to an integrated luminosity of 138\fbinv.
The data selection for capturing the \tttt signal is conducted using dedicated HLT triggers. Given the diverse characteristics of \tttt in different \TAU channels, various HLT triggers are employed to optimize the signal acceptance. In the \otautl channel, both dilepton ($\Pe\Pe$, $\PGm\PGm$, and $\Pe\PGm$) and single-lepton triggers are used to select the signal. The inclusion of a single-lepton trigger enhances efficiency for events where the second lepton's \pt falls below the threshold defined by the dilepton trigger criteria. Specifically, the $\Pe\Pe$ and $\Pe\PGm$ triggers require the leading lepton to have $\pt > 23\GeV$ and the subleading lepton $\pt > 12\GeV$, whereas
for $\PGm\PGm$ triggers, the leading muon must have $\pt > 17\GeV$ and the subleading muon $\pt > 8\GeV$. By requiring one \TAU and two leptons passing the tight offline selection criteria defined in Section~\ref{sec:objects}, the dilepton and single-lepton trigger combination achieves a 93\% efficiency for \tttt, demonstrating the efficacy of the lepton triggers in the \otautl channel.

In contrast to the \otautl channel, the \otauzl and \otauol channels exhibit more hadronic characteristics, with four (three) top quarks decaying hadronically in the \otauzl (\otauol) channel, including hadronic tau lepton decays. Consequently, a combination of hadronic triggers is employed in these channels. These hadronic triggers are structured as a logical OR of triggers with requirements on the numbers of jets and \PQb-tagged jets, the jet \pt, and the scalar sum of the jet \pt (\HT). Multijet triggers lose efficiency under conditions of high instantaneous luminosity, so additional triggers were incorporated, such as a single-jet trigger with high \pt in 2016 and a high-\HT trigger in 2017 and 2018. The complete set of hadronic triggers used is detailed in Table~\ref{tab:fhtriggers}.

\begin{table}[!ht]
  \centering
  \topcaption{%
    Selection criteria for the hadronic triggers in the \otauzl and \otauol channels.
    Multiple criteria are used per year and combined with a logical OR.
    The jet \pt threshold applies to all jets used to satisfy the multiplicity requirement, including any \PQb-tagged jets.
    In the case of the four-jet trigger, the minimum jet \pt is different for each jet.
  }
  \label{tab:fhtriggers}
  \renewcommand{\arraystretch}{1.2}
   \begin{tabular}{lcccc}
     Year & Jets & \PQb-tagged jets & Jet \pt (\GeVns) & \HT (\GeVns) \\
     \hline
     2016 &   $\geq$6 &   $\geq$1 &  $>$40 &  $>$450 \\
          &   $\geq$6 &   $\geq$2 &  $>$30 &  $>$400 \\
          &   $\geq$1 &       \NA & $>$450 &  \NA \\[4pt]
     2017 &   $\geq$6 &   $\geq$1 &  $>$40 &  $>$430 \\
          &   $\geq$6 &   $\geq$2 &  $>$32 &  $>$380 \\
          &   $\geq$4 &   $\geq$3 &  $>$75/60/45/40 & $>$300 \\
          &       \NA &       \NA & \NA & $>$1050 \\[4pt]
     2018 &   $\geq$6 &   $\geq$1 &  $>$36 &  $>$450 \\
          &   $\geq$6 &   $\geq$2 &  $>$32 &  $>$400 \\
          &   $\geq$4 &   $\geq$3 &  $>$75/60/45/40 & $>$330 \\
          &       \NA &       \NA &    \NA & $>$1050 \\
  \end{tabular}
  \renewcommand{\arraystretch}{1.0}
\end{table}

In the \otauzl channel, where events are characterized by high jet and \PQb jet multiplicities, and no prompt leptons, the hadronic trigger combination provides a signal acceptance of 95\% for \tttt events passing the offline selection of one tight \TAU and zero tight leptons.
In the \otauol channel, both combined lepton+\TAU triggers and hadronic triggers are applicable. The lepton+\TAU triggers require an electron (muon) with $\pt > 24$ (20)\GeV paired with a \TAU candidate with $\pt > 30$ (27)\GeV, yielding a signal acceptance of 46\%, limited by the efficiency of the online \TAU reconstruction and identification. The hadronic triggers achieve an acceptance of 86\%, while combining hadronic, single-lepton, and lepton+\TAU triggers increases the total acceptance to 93\%. However, measuring trigger efficiencies across multiple trigger types with different phase-space dependencies introduces systematic complexity. Therefore, only hadronic triggers are employed in the \otauol channel, providing robust efficiency measurements with minimal acceptance loss.

\section{Simulated samples}
\label{sec:mc}

Simulated event samples are indispensable for this analysis: they enable background estimation, guide signal region (SR) optimization, and provide the training data for machine learning classifiers. The samples are generated with Monte Carlo (MC) codes with various matrix-element (ME) generators
used to simulate different processes as described below, and in all cases the NNPDF3.1~\cite{EXT:NNPDF-2017} PDFs at next-to-next-to-leading order (NNLO) accuracy are used.
The simulation of parton showering, hadronization, and underlying event is performed with the \PYTHIA8.2 program~\cite{EXT:Pythia-2015} using the CP5 tune~\cite{CMS:GEN-17-001}.
Simulated pileup interactions are overlaid on each event, and the pileup multiplicity distribution is reweighted to match that observed in data.
All simulated events are processed with a full simulation of the CMS detector based on the \GEANTfour toolkit~\cite{EXT:GEANT4-2002}.

The \tttt signal process is simulated at NLO in QCD with the \MGvATNLO v2.6.5 (abbreviated as MG5) program~\cite{EXT:MG5aMCatNLO-2014}, where the decay of top quarks is simulated with \textsc{madspin}~\cite{EXT:Madspin-2013}.
The background processes of \ttbar production in association with a \PZ (\ttZ) or a \PW (\ttW) boson are simulated as $\ttbar\Pell\Pell$ and $\ttbar\Pell\PGn$, respectively, at NLO in QCD with MG5, thus including nonresonant contributions, and the top quark decays are also simulated with \textsc{madspin}.
The \ttZ sample is generated with a requirement of $m(\Pell\Pell)>10\GeV$ on the dilepton invariant mass from the $\PZ/\PGg^\ast$ decay.
The \ttW sample is generated with up to one additional parton included in the ME simulation.
To eliminate double counting of partons generated with MG5 and \PYTHIA in the \ttW sample, the FxFx matching scheme~\cite{EXT:FxFx-2012} is used, and more details of the specific settings are given in Ref.~\cite{Ferencz:2023fso}.
The production of three top quarks is simulated as $\ttbar\PQt\PAQq$, $\ttbar\PAQt\PQq$, $\ttbar\PQt\PWm$, and $\ttbar\PAQt\PWp$, labeled together as \ttt, at LO with MG5 using the five-flavor scheme (5FS).
The renormalization and factorization scales in the ME calculation
are set dynamically to half the scalar sum of the transverse masses
of all final-state particles for the \tttt, \ttZ, and \ttt samples,
and according to the FxFx merging prescription (as described in
Section~2.2.3 of Ref.~\cite{EXT:FxFx-2012}) for the \ttW sample.

Further background samples simulated with MG5 at NLO in QCD are \ttbar production in association with a photon or Higgs boson, single top quark production (\PZ boson associated and \WZ diboson associated), $\PZ/\PGg^\ast$ production in association with jets (referred to as \Zjets), and \WZ, $\PZ\PGg$, $\PW\PH$, and $\PZ\PH$ diboson production.
Additional background processes simulated at LO with MG5 include \ttbar production in association with two bosons, single top quark production in association with a Higgs boson, and same-sign \WW diboson production.
Double-counting of partons is eliminated with the FxFx matching scheme for the NLO samples and with the matching scheme of Ref.~\cite{EXT:Merging-2008} (referred to as the ``MLM'' scheme) for the LO samples.

The \POWHEG v2 program~\cite{EXT:Powheg-2004, EXT:Powheg-ttbar-2007, EXT:Powheg-2007, EXT:Powheg-singlet-2009, Nason:2009ai, EXT:Powheg-2010, Re:2010bp, EXT:Powheg-ggH-2011, Nason:2013ydw} is used for the simulation of \ttbar production, quark-antiquark-initiated \ZZ and opposite-sign \WW diboson production, and Higgs boson production via gluon and vector-boson fusion at NLO in QCD.

In addition to the inclusive \ttbar sample generated in the 5FS, in which bottom quarks are treated as massless partons inside the proton, the production of \ttbar in association with additional bottom quarks (\ttbb) is modeled using a dedicated sample generated in the four-flavor scheme (4FS).
This dedicated \ttbb sample is essential for the \tttt search, as events with additional high-\pt \PQb jets constitute a major background in signal-enriched regions and require accurate modeling to avoid biasing the measurement.
The \ttbb sample is generated at NLO in QCD with \POWHEG using the 4FS, where the additional \bbbar pair is produced explicitly in the ME calculation with massive \PQb quarks ($m_{\PQb} = 4.75\GeV$).
To avoid double counting, events with additional \PQb quarks (\ie \PQb quarks not from the decay of the top pair) at the parton level with $\pt > 20\GeV$ are modeled with the \ttbb sample, whereas the inclusive \ttbar sample models all other events.
This procedure follows a similar approach employed in the CMS $\ttH(\PH\to\bbbar)$ analysis~\cite{CMS:2025ttHbb}.
The \ttbar and \ttbb samples are referred to collectively as \ttjets in this paper.

The VLL pair signal is modeled at LO using MG5~\cite{EXT:MG5aMCatNLO-2014}, with the 4321 model implemented via the Universal \textsc{Feynrules} Output interface~\cite{Alloul_2014}. Matrix element calculations are interfaced with \PYTHIA8.2~\cite{EXT:Pythia-2015}, employing the CP5 tune~\cite{CMS:GEN-17-001}, for parton showering and hadronization, and the NNPDF 3.1 NNLO PDF set~\cite{EXT:NNPDF-2017}.
In the 4321 model, VLLs form EW doublets with a charged component \VLLE and a neutral component \VLLN, taken to be mass degenerate. Each VLL decays via an off-shell vector leptoquark $\PU_{1}$ to a third-generation quark and a pair of third-generation fermions: $\VLLE \to \PQb\PU_{1}^{\ast} \to \PQb(\PQt\PGnGt)$ or $\PQb(\PQb\PGt)$, and $\VLLN \to \PQt\PU_{1}^{\ast} \to \PQt(\PQt\PGnGt)$ or $\PQt(\PQb\PGt)$. The leptoquark couplings to first- and second-generation SM fermions are set to zero, and the leptoquark mass is fixed at 3.5\TeV. Pair production of VLLs is restricted to SM EW couplings; contributions from \PZpr production have been assessed and found not to affect the conclusions~\cite{VLL_4321_hadronic}. Model parameters, including the leptoquark and \PZpr masses, are sourced from benchmark scenarios addressing the \PB meson anomalies~\cite{4321footprints}. Given the much lighter VLL mass scale, the results are not sensitive to the heavy-boson mass values.
Signal samples are generated for 11 VLL mass hypotheses ranging 500--1000\GeV in 50\GeV steps. The widths of the VLLs are evaluated for each mass, with VLL decays performed within MG5, and any resulting top quark decays simulated with \PYTHIA.

\section{Electron, muon, and \texorpdfstring{\ta}{tau} lepton selection}
\label{sec:objects}

Electrons are reconstructed using a combination of tracker and ECAL measurements~\cite{CMS:EGM-17-001, CMS:DP-2020-021} within the range $\abseta<2.5$. Electrons located in the barrel--endcap transition region $1.44<\abseta<1.57$ are excluded due to nonoptimal reconstruction in this area. To estimate the sign of the electron charge, the curvature of the electron track is evaluated using three different methods, and agreement among all three evaluations is required for each selected electron. This approach reduces background from charge mismeasurements (referred to as ``charge misID'') by a factor of five, achieving an efficiency of about 97\%~\cite{CMS:EGM-13-001}. Muons are reconstructed in the range $\abseta<2.4$ by integrating information from the tracker, muon spectrometers, and calorimeters in a global fit~\cite{CMS:MUO-16-001}. Charge mismeasurements for muons are negligible~\cite{CMS:CFT-09-014, CMS:MUO-17-001}. Electrons and muons are selected with $\pt>10\GeV$ and must be compatible with originating from the PV while fulfilling a ``loose'' set of identification (ID) criteria~\cite{CMS:EGM-17-001, CMS:MUO-16-001}.

Sets of ``loose'' and ``tight'' lepton ID criteria are established for electrons and muons, the same as those used in the \tttt analysis in the 2LSS/3L channel from CMS~\cite{CMS:2023}.
The identification is based on gradient boosted decision trees (BDT) implemented with the \textsc{XGBoost} algorithm~\cite{Chen:2016btl, CMS:MUO-22-001}, with separate classifiers for electrons and muons. These classifiers distinguish prompt leptons, originating from \PW or \PZ boson decays, from nonprompt leptons produced in heavy-flavor decays, or from misidentified jets.
To qualify as a ``tight'' ID, the BDT discriminant must exceed a specified threshold, applied to all selected leptons with $\pt > 10\GeV$. For $\pt > 25\GeV$, this ensures $>$95 (93)\% efficiency for prompt muons (electrons) and a mistagging rate of 1.0 (0.7)\% for nonprompt ones; the prompt efficiency is lower in the $10 < \pt < 25\GeV$ range, as characterized in Ref.~\cite{CMS:2023}. The ``loose'' ID, used for the data-driven estimation of the nonprompt-lepton background, is defined to be a strict superset of the tight ID: leptons either pass the tight ID or, if they fail it, satisfy looser thresholds on the \pt ratio (the ratio of the lepton \pt to the \pt of the jet to which the lepton is matched) and on the \DeepJet score of the nearest jet (the jet closest to the lepton in \DR, or the lepton's own matched jet if it overlaps with one). These thresholds are chosen to make the probability for nonprompt leptons to pass the loose ID approximately equal in simulated \ttbar and \Zjets events, ensuring the validity of the nonprompt-lepton background prediction for all sources of nonprompt leptons.

The \TAU candidates are reconstructed from jets using the ``hadrons-plus-strips'' algorithm~\cite{CMS-PAPERS-TAU-16-003}, which combines one to three charged-particle tracks with energy deposits in the calorimeters to identify \PGt lepton decays to one charged hadron (1-prong) or three charged hadrons (3-prong), optionally accompanied by neutral pions. Candidates with two reconstructed tracks, targeting \PGt lepton decays where one of the three charged hadrons is not reconstructed, are not used in this analysis due to their lower reconstruction quality. To account for photon conversions and bremsstrahlung upstream of the ECAL, neutral pions are reconstructed by clustering electron and photon candidates within a localized $\eta$--$\phi$ region. All \TAU candidates are required to have $\pt > 20\GeV$ and $\abseta < 2.3$. To distinguish genuine \TAU decays from quark- or gluon-initiated jets, and from electrons or muons, the \textsc{DeepTau} v2.1 algorithm~\cite{TAU-20-001} is employed.
Two \TAU selections are defined for this analysis, referred to as ``tight'' and ``loose.''
The tight selection, applied to signal \TAU candidates, requires the medium WP
of the \textsc{DeepTau} discriminator against jets ($D_{\text{jet}}$), the very-very-loose WP
against electrons ($D_{\Pe}$), and the very-loose WP against muons ($D_{\PGm}$).
The $D_{\Pe}$ and $D_{\PGm}$ requirements retain $>$99\% of genuine \TAU while suppressing
electron-to-\TAU and muon-to-\TAU misidentification to the few-percent level, so that the
overall performance is dominated by $D_{\text{jet}}$: the tight selection achieves an
identification efficiency of approximately 70\% for genuine \TAU and a jet misidentification
rate of approximately 0.5\% for jets in \ttbar events~\cite{TAU-20-001}.
The loose selection, used to define the region enriched in misidentified \TAU for the
data-driven estimation of the background from jets misidentified as \TAU, relaxes $D_{\text{jet}}$
to its very-very-loose WP (retaining $\sim$95\% of genuine \TAU while accepting an
order-of-magnitude higher jet misidentification rate than the medium WP) and $D_{\Pe}$ to its
very-very-very-loose WP, while $D_{\PGm}$ is kept at the very-loose WP. The looser $D_{\Pe}$ WP
admits a small additional fraction of electrons misidentified as \TAU, but this contribution
is negligible in the high-jet-multiplicity regions used for the misidentification-rate
measurement.

The \TAU identification performance is closely tied to the analysis sensitivity through a trade-off between two opposing effects driven by the choice of $D_{\text{jet}}$ working point. On the background side, in processes without genuine \TAU decays, such as QCD multijet and all-hadronic \ttbar production, there is a probability for at least one jet to be misidentified as a \TAU candidate that scales as $1 - (1 - f)^{\Njets}$, where $f$ denotes the per-jet misidentification rate and \Njets the jet multiplicity. In the high-multiplicity SR of the \otauzl channel ($\Njets \geq 8$), this combinatorial enhancement makes the background yield highly sensitive to $f$, favoring a tighter WP. On the other hand, the nominal \TAU identification efficiency of approximately 70\% applies only to \TAU candidates within the kinematic acceptance ($\pt > 20\GeV$, $\abs{\eta} < 2.3$); in \tttt events, approximately 30\% of hadronic tau lepton decays fall outside this acceptance, reducing the effective signal efficiency to below 50\% and favoring a looser WP. The medium $D_{\text{jet}}$ WP is chosen as the compromise that maximizes the overall signal sensitivity.

\section{Categorization and analysis strategy}
\label{sec:strategy}

To optimize the sensitivity in SRs and characterize the backgrounds in control regions (CRs), a baseline selection common to both SRs and CRs is first defined. The baseline region is constructed using offline selection criteria placed on the plateau of the trigger efficiency curve as a function of the relevant offline quantities (lepton \pt, \HT, and per-jet \pt), avoiding the turn-on region where trigger efficiency modeling is challenging. Given that the \otauzl and \otauol channels use hadronic triggers, while the \otautl channel employs leptonic triggers, different baseline selections are chosen for each of these channels.

In the \otauzl and \otauol channels, where data are gathered using hadronic triggers, the baseline region is primarily defined by the number of jets (\Njets), number of \PQb jets (\Nbjets), and \HT.
 Specifically, the requirements are $\Njets\geq6$ and $\Nbjets\geq2$. When $\Nbjets\geq3$, the condition is $\HT>480\GeV$ and $\sixjet>38\GeV$, whereas for $\Nbjets<3$, the requirements are $\HT>500\GeV$ and $\sixjet>40\GeV$ to align with the trigger requirements. Subsequently, the numbers of \TAU (\Ntau) and lepton (\Nl) candidates are specified for each channel: the \otauzl channel requires $\Ntau=1$ and $\Nl=0$, whereas the \otauol channel requires $\Ntau=1$ and $\Nl=1$.

For the \otautl channel, the lepton triggers are used to capture the signal. The baseline selection
first requires the leading and subleading
lepton \pt to be $>$25 and $>$20\GeV, respectively. The $\HT > 200\GeV$, $\Njets \geq 2$, and $\Nbjets \geq 1$ requirements are also imposed in the baseline selection to improve the sensitivity. To reject the Drell--Yan and \ttZ backgrounds, the events with two leptons of opposite sign and same flavor (OSSF), with the invariant mass ($m(\Pell\Pell, \text{OSSF})$) within the \PZ boson mass window, \ie, $\abs{m(\Pell\Pell, \text{OSSF}) - m_{\PZ}} < 15\GeV$, are vetoed.
Lastly, the selection requires $\Ntau = 1$ and $\Nl = 2$ to focus on the signal in the \otautl channel.

Following the baseline selection, the SRs and CRs are defined to optimize sensitivity and validate background estimation, respectively. For the \otauzl channel, the SR (\otauzlSR) requires $\Njets \geq 8$ and $\Nbjets \geq 3$ in addition to the baseline criteria. Additionally, a nonprompt-\TAU background measurement region (\otauzlMR) and a validation region (\otauzlVR) are implemented. The \otauzlMR and \otauzlVR share the same selection criteria as the \otauzlSR, except for modifications in \Njets and \Nbjets. Specifically, the \otauzlMR is characterized by $\Njets \geq 6$ and $\Nbjets = 2$, whereas the \otauzlVR requires $\Njets \in \{6, 7\}$ and $\Nbjets \geq 3$; the VR tests the nonprompt-\TAU prediction at the same $\Nbjets \geq 3$ requirement as the SR.
The MR provides a large, signal-free sample in which to measure the misidentification rate, while the VR checks that the rate measured at $\Nbjets = 2$ remains valid for the heavier-flavor jet composition of the $\Nbjets \geq 3$ selection, in a jet multiplicity range where the \tttt contribution is negligible.

For the \otauol channel, the SR (\otauolSR) requires $\Njets \geq 7$ and $\Nbjets \geq 3$. This selection emphasizes the distinct signal characteristics while retaining flexibility for subsequent multivariate optimization. A CR (\otauolCR) is defined to validate the predominant background from \ttbar processes, characterized by either $\Njets < 7$ or $\Nbjets < 3$.

In the \otautl channel, where one top quark decay produces a \TAU, two top quarks decay leptonically, and the last one decays hadronically, the SR (\otautlSR) is defined by $\Njets \geq 4$ and $\Nbjets \geq 2$. Within the \otautlSR, the dominant backgrounds arise from \ttbar, \ttH, \ttZ, and \ttW processes, with \ttH, \ttZ, and \ttW collectively referred to as \ttX.
These backgrounds are validated in a CR (\otautlCR), which is characterized by $\Njets < 4$ or $\Nbjets < 2$.

\begin{figure}[!ht]
    \centering
    \includegraphics[width=\textwidth]{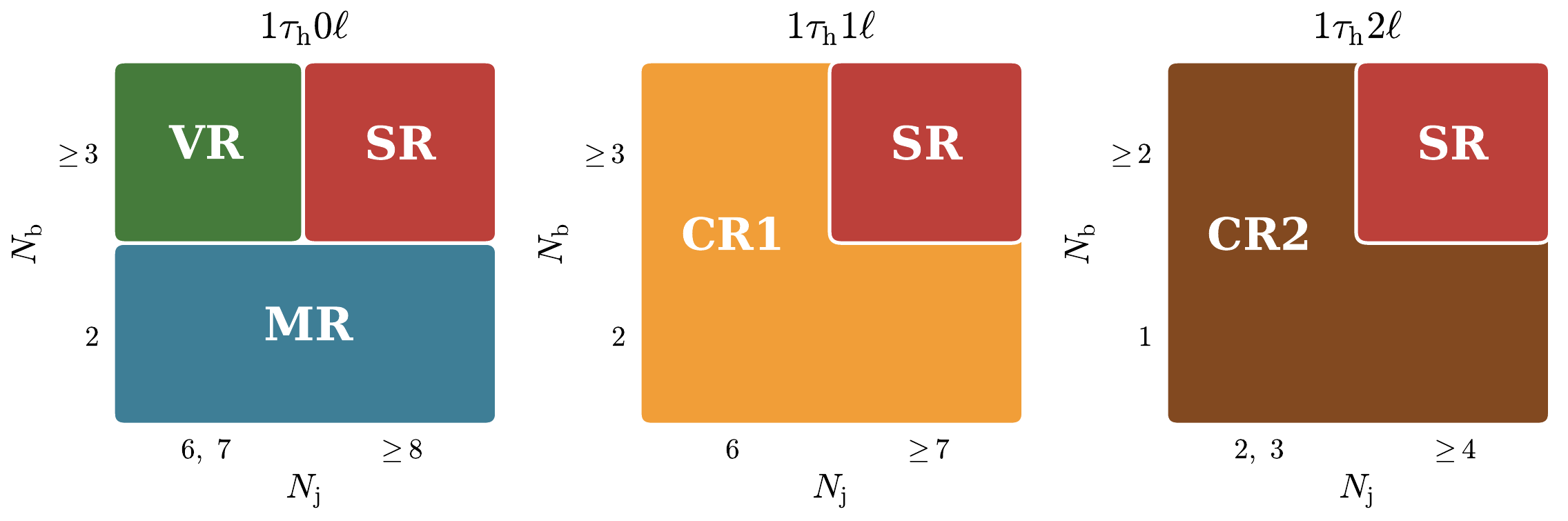}
    \caption{Region definitions for the \otauzl (left), \otauol (middle), and \otautl (right) channels. SR denotes the signal region, CR the control region used for background validation, MR the measurement region in which the \TAU misidentification rate is determined, and VR the validation region for the nonprompt-\TAU background prediction. The baseline selection for \otauzl and \otauol is different from that of \otautl.}
    \label{fig:regionDef}
\end{figure}

The definitions of the SRs, CRs, MR, and VR for the \otauzl, \otauol, and \otautl channels are summarized in Table~\ref{tab:subchannel}. A schematic sketch illustrating the CR definitions with regard to the SR for each channel is available in Fig.~\ref{fig:regionDef}.

\begin{table}[!ht]
  \centering
  \topcaption{Region definition for the \otauzl, \otauol, and \otautl channels.
   In the \HT and \sixjet columns, the value outside (inside) parentheses applies to the $\Nbjets < 3$ ($\Nbjets \geq 3$) selection; both are listed only for \otauolCR, which spans both. All other hadronic regions have a fixed \Nbjets requirement and list a single value.
   For \otauolCR and \otautlCR, the selection of \Njets and \Nbjets of the corresponding SRs is vetoed to ensure no overlap with SRs.
   }
  \label{tab:subchannel}
  \renewcommand{\arraystretch}{1.1}
  \cmsTable{\begin{tabular}{l  c c c c ccc c}
    Channel & \Ntau\smash[t]{\huge\strut} & \Nl & \Njets & \Nbjets & \HT (\GeVns) & \sixjet (\GeVns) & $\pt^{\text{\Pell}}$ (\GeVns) & other (\GeVns)\\
       \hline\noalign{\vskip 3pt}
    \otauzlSR & 1 & 0 & $\geq$8 & $\geq$3 &  $>$480 & $>$38 & \NA & \NA \\
        \otauzlMR & 1 & 0 & $\geq$6  & $=$2   &  $>$500 & $>$40 & \NA & \NA \\
        \otauzlVR & 1 & 0 & 6, 7 & $\geq$3 &  $>$480 & $>$38 & \NA & \NA \\[4pt]
       \otauolSR & 1& 1 & $\geq$7 & $\geq$3 & $>$480 & $>$38 & $>$10 & \NA \\
       \otauolCR & 1& 1 & $\geq$6 & $\geq$2 & $>$500 (480) & $>$40 (38)& $>$10 & \NA \\[4pt]
       \otautlSR & 1 & $2$ & $\geq$4 & $\geq$2 & $>$200 & \NA& $\pt^{\Pell_1}>25$, $\pt^{\Pell_2}>20$ & $\abs{m(\Pell\Pell, \text{OSSF}) - m_{\PZ}} > 15$ \\
       \otautlCR & 1 & $2$ & $\geq$2 & $\geq$1 & $>$200 & \NA& $\pt^{\Pell_1}>25$, $\pt^{\Pell_2}>20$ & $\abs{m(\Pell\Pell, \text{OSSF}) - m_{\PZ}} > 15$ \\
      \end{tabular}}
\end{table}

Compared with backgrounds, the \tttt signal is characterized by a higher multiplicity of jets and \PQb jets, larger \HT, harder \TAU and lepton \pt spectra, with variations observed across different channels. To fully exploit the rich signature of \tttt in \TAU final states,
a binary BDT based on the adaptive boosting (\textsc{AdaBoost}) algorithm, trained to separate signal from the combined background, is employed in each of the SRs, separately. This BDT, trained using the TMVA program~\cite{EXT:TMVA-2007}, is designed to achieve optimal separation between the signal and backgrounds.

The input variables are chosen to capture these distinguishing kinematic features, with chan\-nel-specific variables reflecting the different background compositions in each SR.
Initially, basic kinematic variables such as \pt, \sigeta, and $\phi$ of the objects are considered. For the \PQb jet objects, \DeepJet information is used: in the \otauol and \otautl channels, where the major backgrounds are modeled with MC simulations, the medium and tight \DeepJet WP information is used as input. Conversely, in the \otauzl channel, the full \DeepJet score distribution is used as input, since the dominant background is derived from control samples in data and therefore avoids the simulation-modeling uncertainty otherwise associated with the score shape. To capitalize on hadronic top quark decay information, variables such as \HT, the magnitude of the vector \pt sum of jets (\HTmiss), \Njets, \Nbjets, centrality ($\mathcal{C} = \sum p_{\mathrm{T},\PQj} / \sum E_{\PQj}$), and sphericity~\cite{Bjorken:1969wi} are considered. Additionally, the transverse mass (\mt), defined for a set of objects as $\sqrt{\smash[b]{(\sum\ET)^2 - (\sum\vec{p}_{\text{T}})^2}}$, and the \mtt variable~\cite{mt2}, which extends \mt to events with two decay chains each containing invisible particles, are used. The \mt of the \TAU and \ptmiss probes the leptonic decay of a single top quark, whereas \mtt probes the decay topology of a top quark pair. The object combinations used are listed in Table~\ref{tab:BDTinput_summary}.

\begin{table}[!ph]
  \centering

\topcaption{Most important BDT input variables for the \tttt and VLL searches, ranked by TMVA importance~\cite{EXT:TMVA-2007} (separation gain of the node splits on each variable, weighted by the number of training events per node). Variables in the top 10 of any channel and search are listed, with the \tttt BDT rank followed by the VLL BDT rank ($m_{\mathrm{VLL}} = 600\GeV$) in parentheses. A single number (parenthetical entry) is in the top 10 for \tttt (VLL) only; a dash (\NA) for neither.}

  \label{tab:BDTinput_summary}
  \renewcommand{\arraystretch}{1.1}
      \cmsTable[0.9]{\begin{tabular}{llccc}
          Variable & Definition & \otauzl & \otauol & \otautl\smash[t]{\huge\strut} \\
          \hline
          $\sum D_{\PQb}$ & Sum of jet \DeepJet scores & 1 & \NA & \NA \\
          \ptmiss & Missing transverse momentum & 2 (3) & \NA & \NA \\
          $\mathcal{C}$ & Event centrality & 3 (4) & 2 (1) & \NA \\
          $\eta_{j_{\TAU}}$ & Pseudorapidity of jet matched to \TAU & 4 & \NA & 1 \\
          $\DR^{\text{min}}(\PQb,\PQb)_{\text{M}}$ & Minimum \DR between medium \PQb jets & 5 & 5 & (6) \\
          $D_{\PQb}^{j_1}$ & \DeepJet score of leading jet & 6 & \NA & \NA \\
          $D_{\PQb}^{j_2}$ & \DeepJet score of subleading jet & 7 & \NA & \NA \\
          $\pt^{j_7}$ & \pt of seventh jet & 8 & 8 & \NA \\
          $D_{\PQb}^{j_3}$ & \DeepJet score of third jet & 9 & \NA & \NA \\
          $D_{\PQb}^{j_8}$ & \DeepJet score of eighth jet & 10 & \NA & \NA \\
          $m(\PQb,\PQb)_{\text{T}}$ & Invariant mass of all tight \PQb jets & (6) & 1 (4) & \NA \\
          $\HT^{1\text{-}4}/\HT^{\geq5}$ & Ratio of \HT of leading four jets to rest & \NA & 3 & \NA \\
          $\DR^{\text{min}}(\PQb,\TAU)_{\text{M}}$ & Minimum \DR between medium \PQb jet and \TAU & \NA & 4 & 4 (8) \\
          $m(\PQb,\PQb)_{\text{M}}$ & Invariant mass of all medium \PQb jets & \NA & 6 & \NA \\
          \Njets & Jet multiplicity & \NA & 7 & \NA \\
          $\mtt(\TAU,\Pell,\ptmiss)$ & \mtt of \TAU, lepton, and \ptmiss & \NA & 9 & 10 \\
          $\DR^{\text{min}}(\PQb,\PQb)_{\text{T}}$ & Minimum \DR between tight \PQb jets & \NA & 10 (8) & (9) \\
          $N_{\PQb}^{\text{M}}$ & Number of medium \PQb jets & \NA & \NA & 2 \\
          $\pt^{j_5}$ & \pt of fifth jet & \NA & \NA & 3 \\
          $\eta_{\Pell_2}$ & Pseudorapidity of subleading lepton & \NA & \NA & 5 \\
          $\DR(\TAU,\Pell_1)$ & \DR between \TAU and leading lepton & \NA & \NA & 6 (2) \\
          $\eta_{\Pell_1}$ & Pseudorapidity of leading lepton & \NA & \NA & 7 \\
          $\DR^{\text{min}}(j,j)$ & Minimum \DR between jets & \NA & \NA & 8 (10) \\
          $\ptmiss/\HT$ & Ratio of \ptmiss to \HT & \NA & \NA & 9 (3) \\
          $\pt^{\TAU}$ & \pt of \TAU & (1) & (2) & \NA \\
          \HTmiss & Magnitude of vector \pt sum of jets & (2) & (10) & \NA \\
          $\sum_{i=1}^{4} D_{\PQb,i}$ & Sum of four highest jet \DeepJet scores & (5) & \NA & \NA \\
          $\pt^{\PQb_3,\text{M}}$ & \pt of third medium \PQb jet & (7) & (6) & \NA \\
          $\pt^{\PQb_2,\text{M}}$ & \pt of subleading medium \PQb jet & (8) & \NA & \NA \\
          $\mtt(\PQb,\PQb)_{\text{T}}$ & \mtt of tight \PQb jet pair and \ptmiss & (9) & \NA & \NA \\
          $\pt^{\PQb_1,\text{M}}$ & \pt of leading medium \PQb jet & (10) & \NA & \NA \\
          $\pt^{\PQb_3,\text{T}}$ & \pt of third tight \PQb jet & \NA & (3) & \NA \\
          $\pt^{\PQb_1,\text{T}}$ & \pt of leading tight \PQb jet & \NA & (5) & \NA \\
          $\mt(\TAU,\ptmiss)$ & Transverse mass of \TAU and \ptmiss & \NA & (7) & \NA \\
          $S$ & Sphericity & \NA & (9) & \NA \\
          $\mt(\text{jets})$ & Transverse mass of jet system & \NA & \NA & (1) \\
          $\eta_{j_2}$ & Pseudorapidity of subleading jet & \NA & \NA & (4) \\
          $\DR^{\text{min}}(\PQb,\Pell)_{\text{M}}$ & Minimum \DR between medium \PQb jet and lepton & \NA & \NA & (5) \\
          $\abs{\eta_{\TAU}}$ & Absolute pseudorapidity of \TAU & \NA & \NA & (7) \\
      \end{tabular}}
\end{table}

With all the object-level and event-level information considered, there are over 100 variables available for the BDT training. To simplify training and potentially reduce the impact of systematic uncertainties while maintaining optimal training performance, a small subset of variables is selected using the ``correlation removal'' method as the final input variables for each channel.
Starting from the full set of variables, linear (Pearson) correlations between all variable pairs are evaluated. At each step, the variable with the smallest contribution to the classification performance among highly correlated pairs is removed, and the BDT is retrained.
Only variables that contribute to an increase in the area under the receiver operating characteristic curve are retained, resulting in approximately 25 variables per channel.
The final list of variables for the \otauzl, \otauol, and
\otautl channels in the \tttt study is presented in
Table~\ref{tab:BDTinput_summary}, which shows the ten
highest-ranked variables in each channel, as determined by the
TMVA algorithm.

In the VLL search within the context of the 4321 model, the SRs and CRs are defined identically to those in the \tttt analysis; however, the \tttt process is treated as a background. Given the distinct characteristics of the VLL pairs compared to \tttt, a separate set of input variables is selected for the VLL BDTs in each channel, as detailed in Table~\ref{tab:BDTinput_summary}. To optimize sensitivity, separate BDTs are trained for each VLL mass point, ranging from 500 to 1000\GeV in 50\GeV intervals.

\section{Background estimation}
\label{sec:background}

Accurate background estimation is essential for reliable interpretation of the observed data, whether in the context of a cross section measurement or an exclusion limit. To effectively estimate the background, it is categorized into two components based on whether the background passes object selection from a prompt or nonprompt source. Background events containing a lepton or \TAU that passes the tight selection and originates from a prompt source, such as genuine leptons or \TAU particles produced in the primary hard scattering process, are classified as prompt background. This component is modeled using MC simulations, corrected with well-measured scale factors to ensure accuracy.
Conversely, if a background event contains a lepton or \TAU that passes the tight selection but does not originate from a prompt source, it is classified as a nonprompt-lepton or nonprompt-\TAU background. Estimating these backgrounds requires an approach based on control samples in data, typically using a region enriched in misidentified objects. This method is necessary due to the challenges in accurately measuring the efficiency discrepancies between the observed events and MC simulations for various sources of misidentified objects.

The prompt and nonprompt components of a given simulated process are separated using generator-level matching of the selected tight lepton and \TAU to a prompt parent (\PW, \PZ, or top quark decay product); events with such a match enter the prompt component (modeled from simulation, as introduced above), while the remaining events are discarded from the simulated estimate and replaced by the data-driven estimate of the nonprompt-lepton and nonprompt-\TAU backgrounds. The composition of backgrounds can vary significantly across different \TAU channels. In the \otauzl channel, major sources of background include QCD, \ttjets, and \ttX reactions. Notably, all of the QCD background and approximately half of the \ttjets background arise from misidentified \TAU candidates, whereas the remaining processes contribute as prompt background.
Less prominent backgrounds encompass single top quark processes, \Wjets, diboson and triboson production, Higgs boson production, top quark pair production in association with two bosons, \ttt, and contributions from photon conversions. Despite sharing a similar final-state topology with \tttt, the \ttt production cross section is approximately one order of magnitude smaller, and its contribution to the selected event yields is negligible compared to the dominant \ttjets and \ttX backgrounds. Due to their relatively low contributions, these less prominent processes, except for single top quark and \Wjets production, are grouped together as minor background.

The \otauol and \otautl channels exhibit greater sensitivity than the \otauzl channel, with primary backgrounds arising from \ttjets and \ttX production. In the \otauol channel, approximately half of the \ttjets and \ttX backgrounds originate from a prompt \TAU source. For the \otautl channel, none of the \ttjets background arises from prompt sources, whereas 80\% of \ttX stem from prompt \TAU. In both channels, the nonprompt-lepton and nonprompt-\TAU backgrounds are estimated using control samples in data, which will be described in detail in this Section.

The MC samples used for the prompt background prediction are normalized to the state-of-the-art cross sections.
Specifically, the \ttbar cross section used for MC normalization is $833.9\pmasym{+29.3}{-36.6}\pb$, calculated at NNLO plus next-to-next-to-leading-logarithm (NNLL) accuracy in QCD using the \textsc{top++}~v2.0 program~\cite{Beneke:2011mq, Cacciari:2011hy, Barnreuther:2012wtj, Czakon:2012zr, Czakon:2012pz, Czakon:2013goa, Czakon:2011xx}.
After the overlap removal procedure (described in Section~\ref{sec:mc}), the combined \ttjets (\ttbar and \ttbb) sample is normalized to this inclusive 5FS \ttbar cross section.
The \ttW prediction is normalized to a cross section of \ttwpred, computed at NLO accuracy in QCD and EW theory~\cite{Frederix:2021agh}, \ttZ to \ttzpred, and \ttH to $504 \pm 39\fb$, both computed at NLO+NNLL accuracy~\cite{Kulesza:2020nfh}.
For single top quark production, the $t$-channel cross section is normalized to $217 \pm 10\pb$ calculated at NLO accuracy in QCD~\cite{Aliev:2010zk, Kant:2014oha}, the $s$-channel to $10.3 \pm 0.4\pb$ at NLO accuracy~\cite{Aliev:2010zk, Kant:2014oha}, the $\PQt\PW$-channel to $79.3 \pm 2.9\pb$ calculated at NLO+NNLL accuracy~\cite{Kidonakis:2021vyk}, and the \tZq process to $94.2 \pm 3.0\fb$, computed at NLO accuracy for the leptonic \PZ boson decay ($m_{\Pell\Pell} > 30\GeV$)~\cite{CMS:TOP-18-008}.
The minor background categories are dominated by the \ttgamma and diboson processes. The \ttgamma production cross section is normalized to $3.96 \pm 0.12\pb$, computed at NLO accuracy in QCD for a generated photon with $\pt > 10\GeV$~\cite{Melnikov:2011ta}, whereas the diboson cross sections are $118.7 \pm 3.0\pb$ for \WW and $16.5 \pm 0.5\pb$ for \ZZ, both computed at NNLO accuracy in QCD~\cite{Gehrmann:2014bra,Cascioli:2014yka}, and $4.9 \pm 1.2\pb$ for \WZ ($\to 3\Pell\PGn$, $\mathcal{B} = 10.6\%$) at NLO accuracy~\cite{Campbell:2011bn}.

The method used for estimating the nonprompt-lepton and nonprompt-\TAU backgrounds is the ``tight-to-loose'' ratio method~\cite{CMS:SUS-15-008, CMS:HIG-19-008, CMS:TOP-21-011}. The core idea behind this method involves first measuring the probability that a loose lepton or \TAU, which is nonprompt, will pass the tight selection criteria, referred to as the misidentification rate, in a region enriched in nonprompt or misidentified candidates. The nonprompt background in a given region is then estimated from events passing the same selection, except that the lepton or \TAU candidate passes the loose but fails the tight criteria. Each such event is weighted by the transfer factor $f/(1 - f)$, where $f$ is the misidentification rate of the candidate, with the weights combined accordingly in events with more than one such candidate.
The contribution of prompt leptons and genuine \TAU to the loose-but-not-tight sample, estimated from simulation, is subtracted both in the measurement of the misidentification rate and in the regions where it is applied.
The misidentification rate for leptons is measured separately for electrons and muons, as functions of \pt and \abseta, in an observed data sample enriched with events predominantly comprising jets produced through the strong interaction, ensuring that most selected leptons in this sample are nonprompt. In the \otauol and \otautl SRs, the contribution of nonprompt leptons is very small, and a normalization uncertainty of 30\% is assigned to the nonprompt-lepton background estimate, following the validation of the tight-to-loose method in Ref.~\cite{CMS:2023}, to account for any potential bias in the method.

\begin{figure}[!ph]
    \centering
    \includegraphics[width=.41\textwidth]{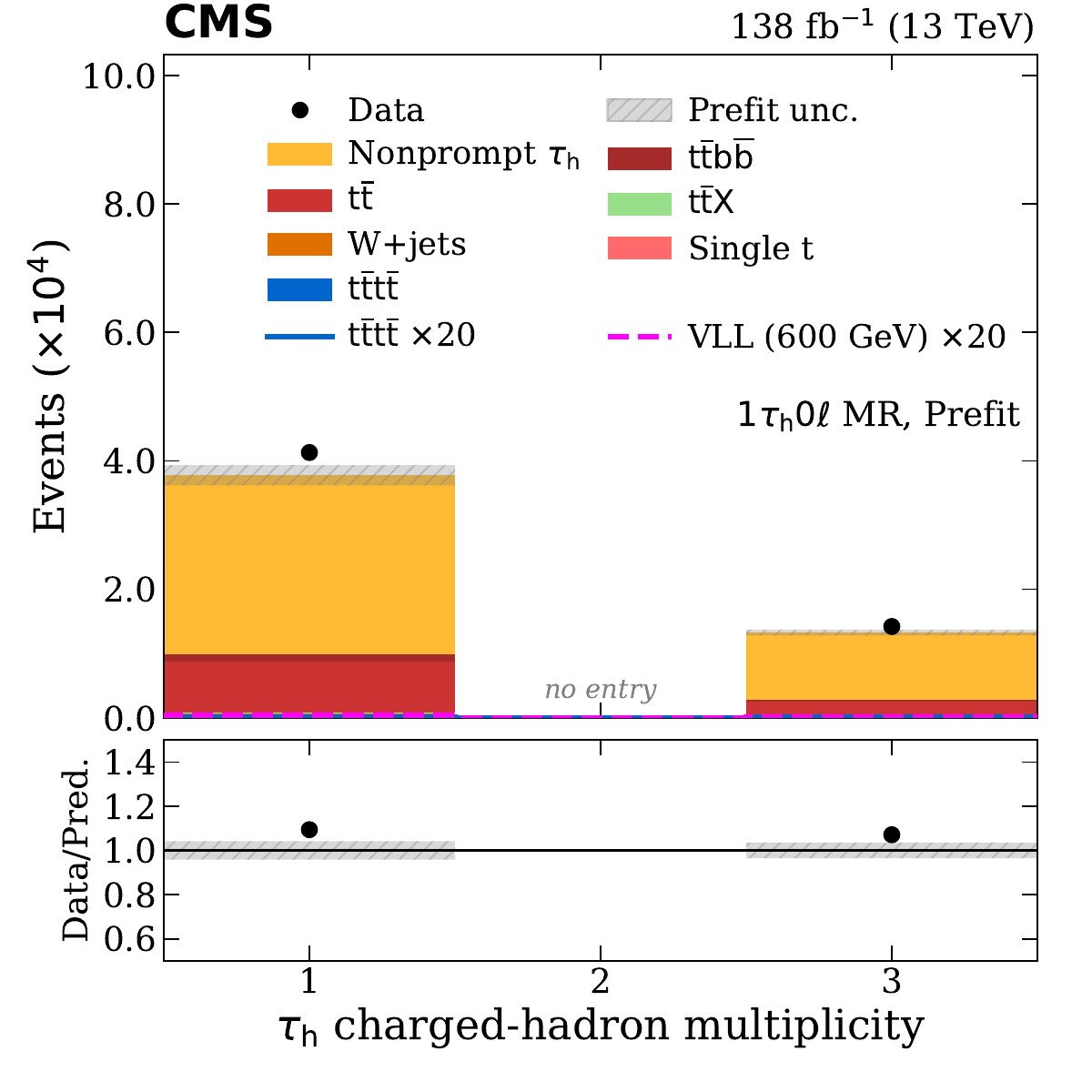}
    \includegraphics[width=.41\textwidth]{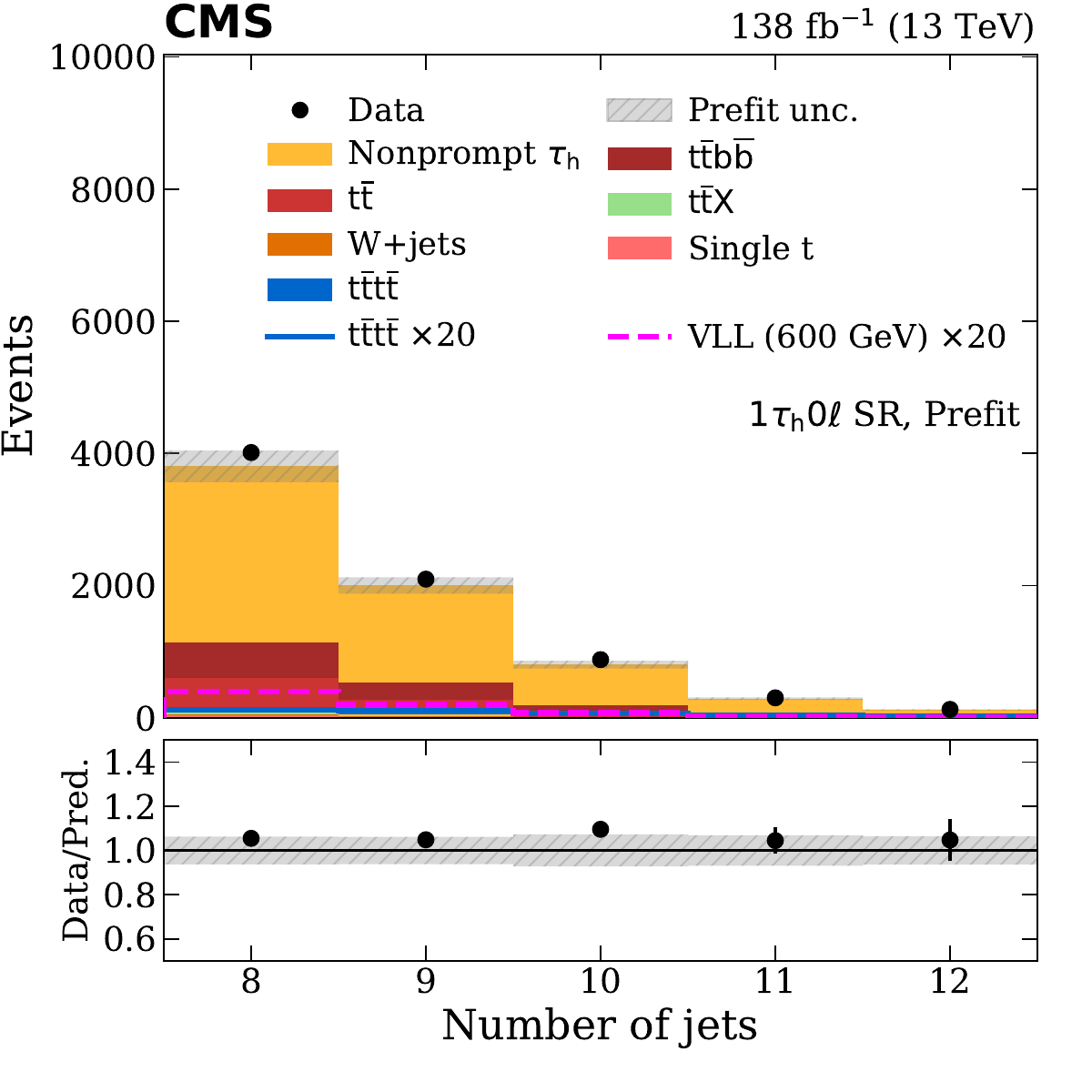}\\
    \includegraphics[width=.41\textwidth]{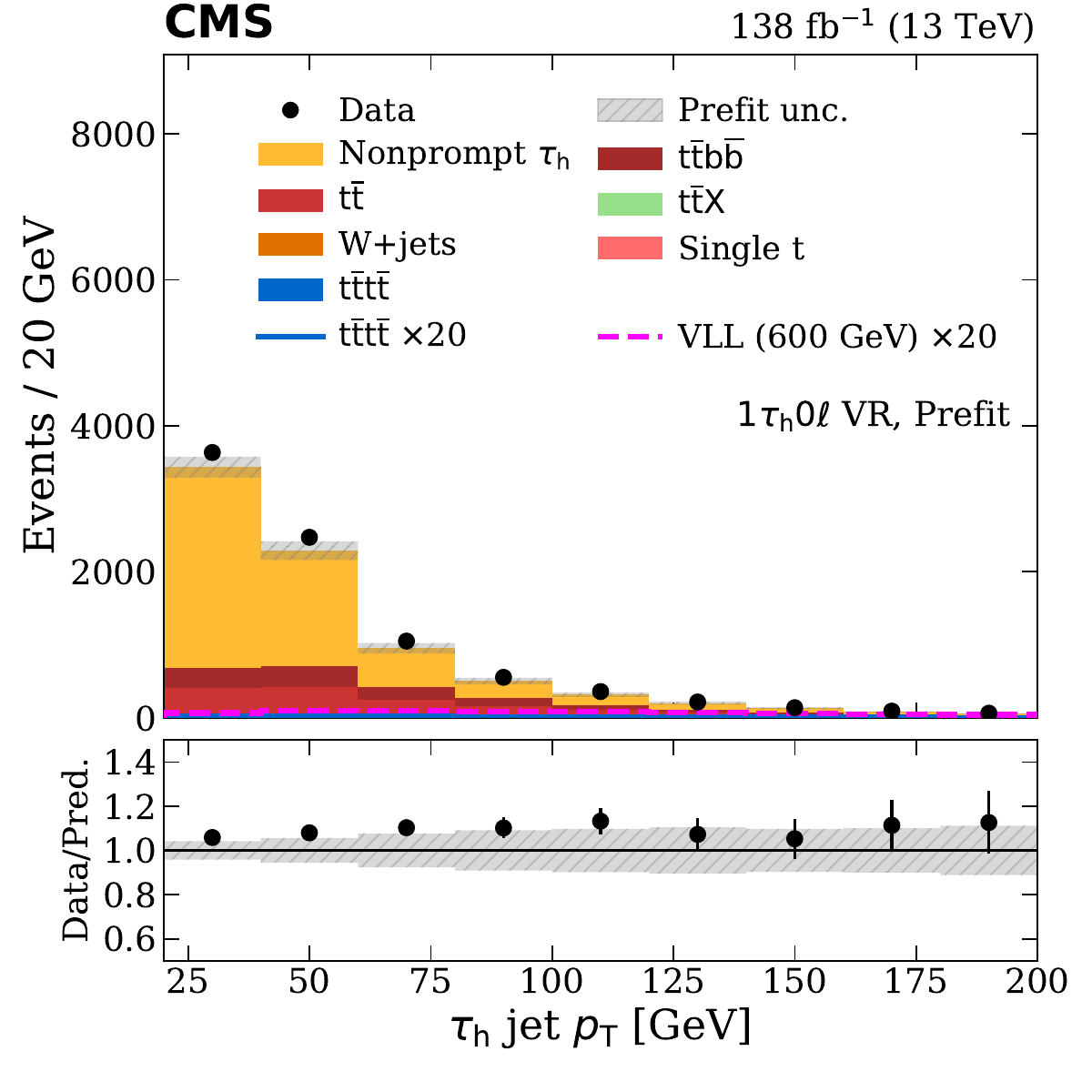}
    \includegraphics[width=.41\textwidth]{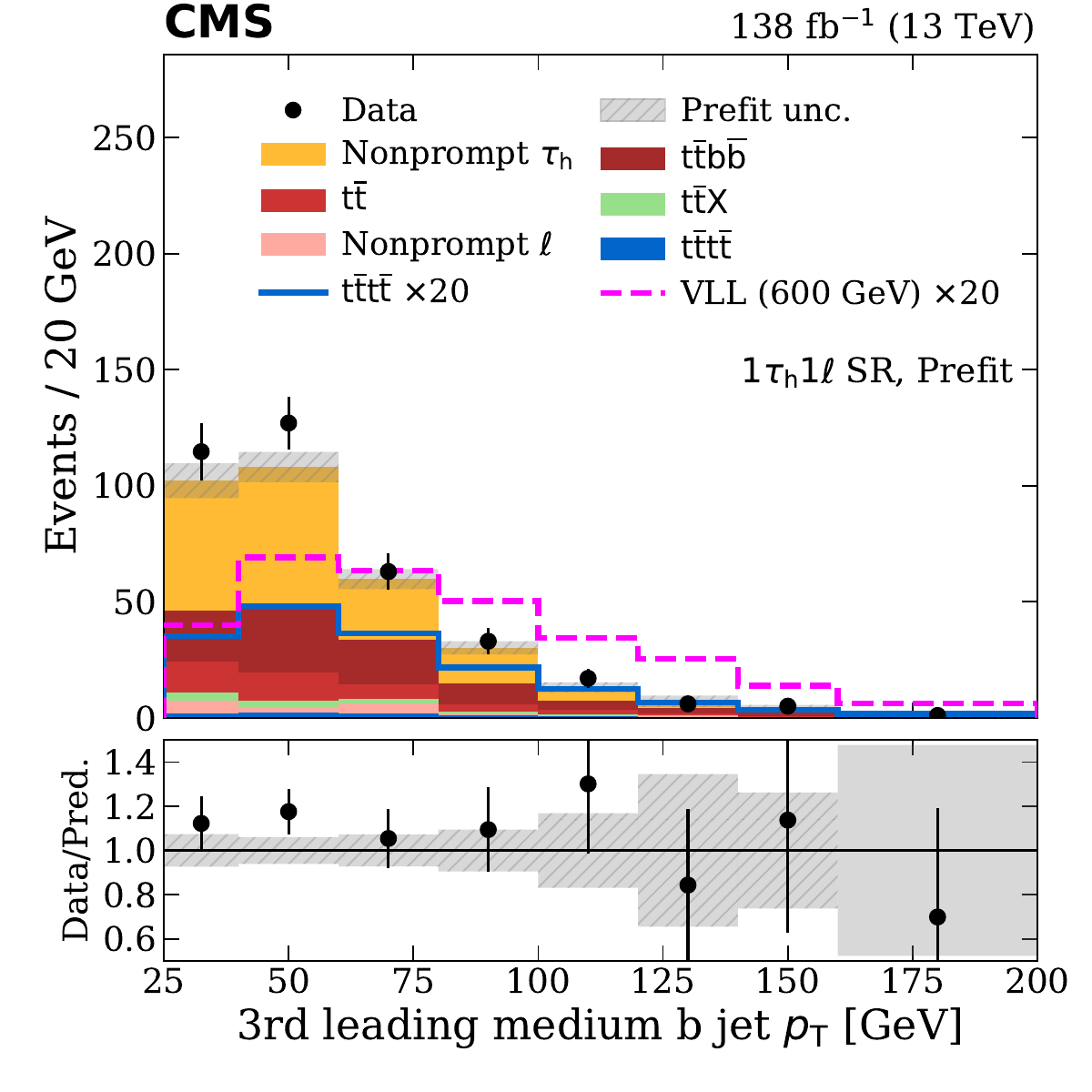}\\
    \includegraphics[width=.41\textwidth]{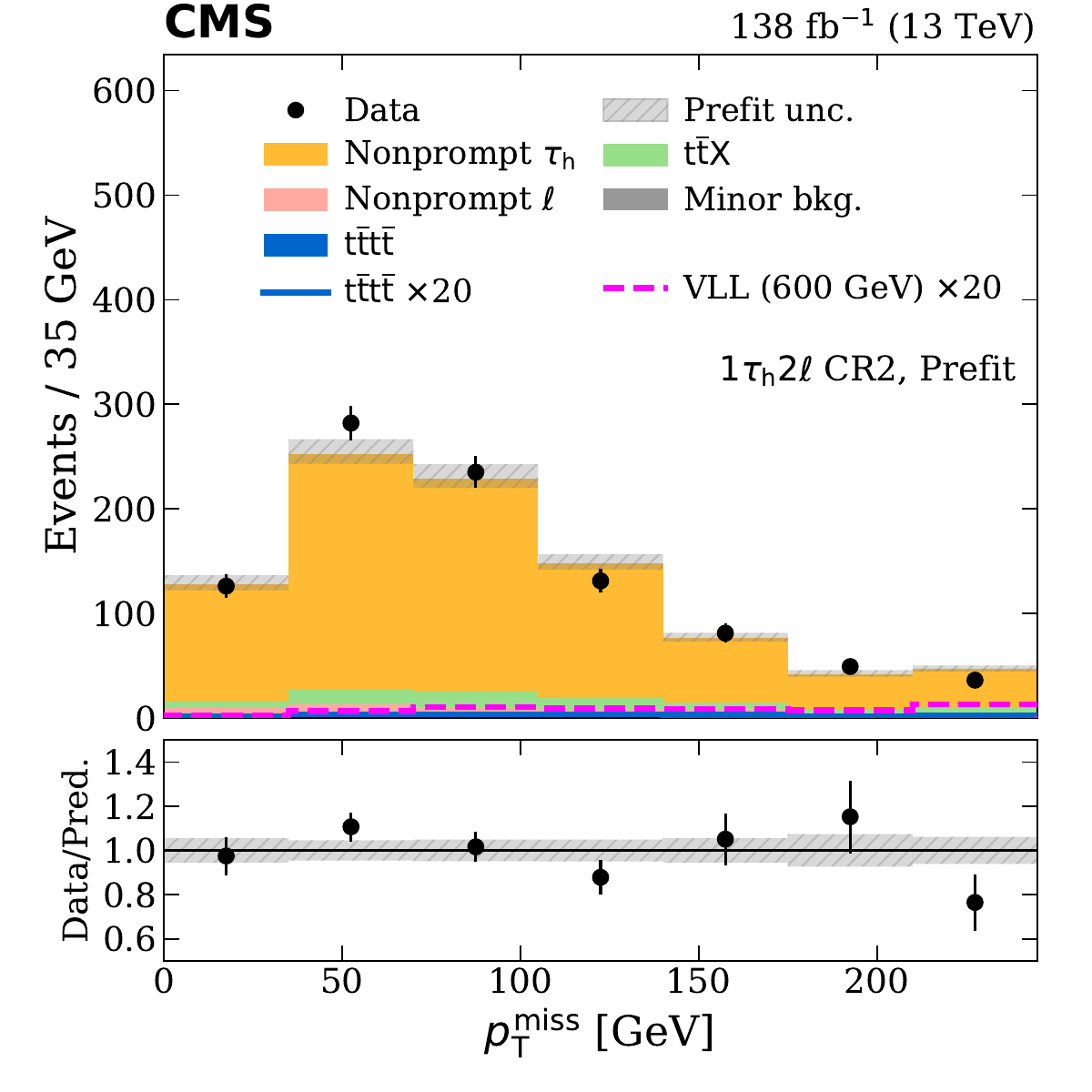}
    \includegraphics[width=.41\textwidth]{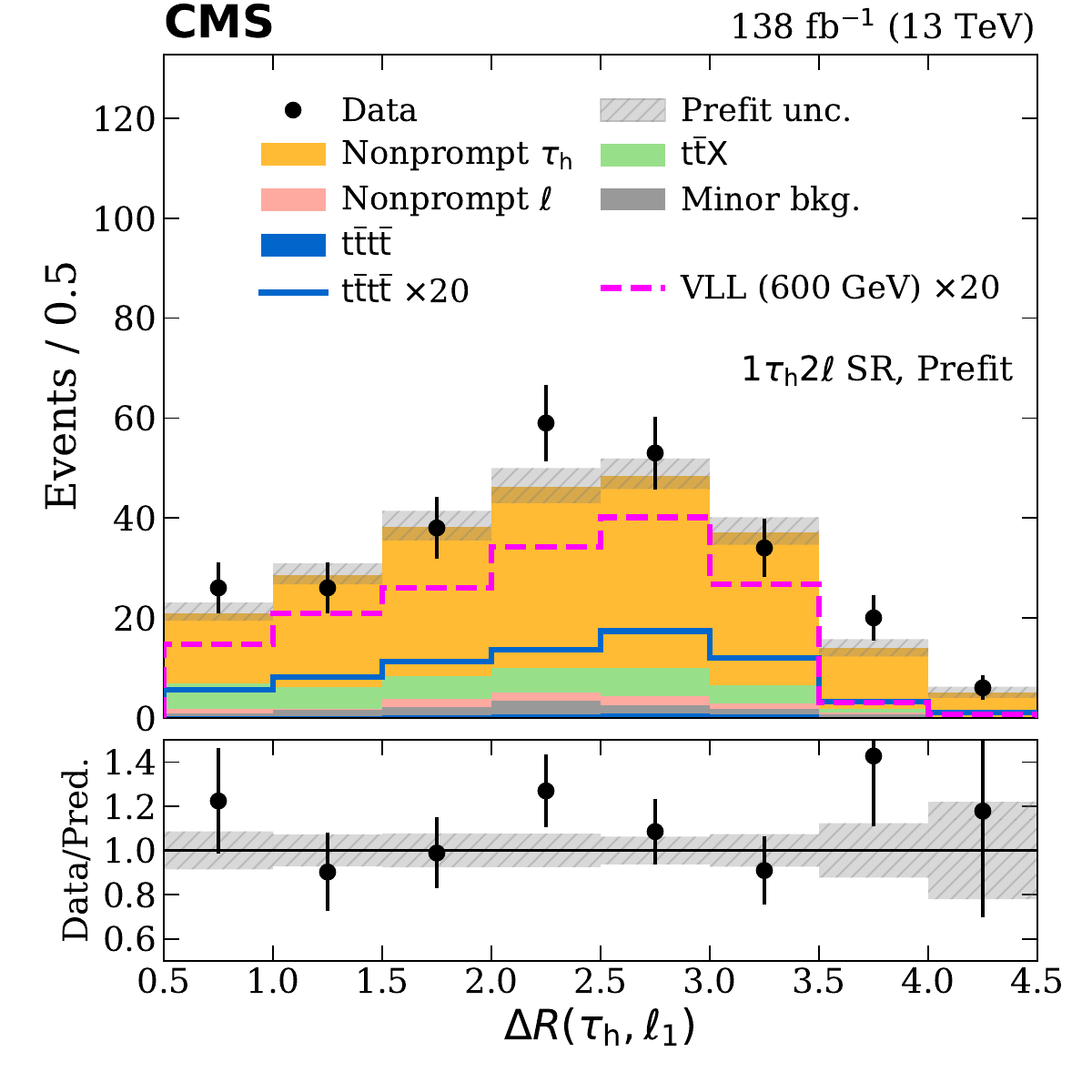}
    \caption{Observed data (points) and predicted yields (stacked histograms) for
selected variables across the analysis regions: the \TAU charged-hadron
multiplicity in \otauzlMR (upper left), the jet multiplicity in \otauzlSR
(upper right), the \pt of the jet matched to \TAU in
\otauzlVR (middle left), the \pt of the third-leading medium \PQb jet in
\otauolSR (middle right), the \ptmiss in \otautlCR (lower left), and the
\DR between the \TAU and the leading lepton in \otautlSR (lower right).
 Vertical bars on the data points show
the statistical uncertainty, and the light grey bands show the total uncertainty
in the prediction.}
    \label{fig:fakeTau}
\end{figure}

The misidentification rate for \TAU is measured in the \otauzlMR region, which is populated with events containing a jet misidentified as a \TAU and has a similar jet-flavor composition to that of the SRs.
This similarity in the jet-flavor composition of misidentified \TAU candidates is critical for accurately predicting the nonprompt-\TAU background in the SRs, as the rate can differ significantly for different jet flavors. For instance, charm quark (\PQc quark) and light-quark jets can mimic \TAU signatures more readily; \PQc quark jets, whose hadronic decay signatures resemble those of genuine \TAU, and light-quark jets, whose lower color charge produces narrower showers, result in a higher rate compared to \PQb quark and gluon jets.
The misidentification rate depends on the jet \pt, \abseta, and charged-hadron multiplicity ($n_{\text{prong}}$) and is therefore measured as a function of these variables. Using the measured rate, the nonprompt-\TAU background prediction is validated against observed data in the \otauzlMR, \otauzlVR, \otauolCR, and \otautlCR regions. In the \otautlCR region, the jet-flavor mix of the misidentified-\TAU candidates in the low jet multiplicity bins ($\Njets < 4$) differs from that in the \otauzlMR. A scale factor of 1.2, derived from data-to-simulation comparisons, is applied to the rate in these bins to absorb this difference. Good agreement is observed between the prediction and data across all kinematic variables after this correction, as shown in Fig.~\ref{fig:fakeTau}. The scale factor is applied only to the low jet multiplicity bins in this CR and is not propagated to other regions. No uncertainty due to this ad hoc correction is assigned, because this CR is used only for background validation and is not included in the fit.

\section{Systematic uncertainties}
\label{sec:syst}

Systematic uncertainties arise from factors that influence either the event yield or the shape of the BDT discriminant distribution. Nuisance parameters affecting only the overall normalization of a process are assigned log-normal probability density functions and are referred to in the following as rate uncertainties. Nuisance parameters affecting the shapes of distributions are assigned unit-width Gaussian constraints, with the effect on the BDT discriminant determined by interpolation between varied templates~\cite{CMS:NOTE-2011-005}. Unless otherwise noted, the uncertainties described below are treated as shape uncertainties. Experimental uncertainties are discussed first, followed by theoretical uncertainties.

The measured integrated luminosity values for the three data-taking years have uncertainties between 1.2 and 2.5\%~\cite{CMS:LUM-17-003, CMS:LUM-17-004, CMS:LUM-18-002}, with an overall rate uncertainty of 1.6\% for the combined data set, affecting both the background predictions from simulation and the measurement of the \tttt cross section.
To evaluate the uncertainty in the distribution of pileup events in simulation, the total \pp inelastic cross section is varied by $\pm$4.6\%~\cite{CMS:FSQ-15-005}.

The efficiency of the tight ID selection of electrons and muons is measured in data and simulation
 with the ``tag-and-probe'' method in $\PZ\to\Pell\Pell$ events~\cite{CMS:EWK-10-002, CMS:EGM-17-001, CMS:MUO-16-001}.
Per-lepton correction factors are derived and applied to simulated events, and statistical and systematic uncertainties are considered, with overall uncertainty values typically below 2.6 (0.5)\% for electrons (muons) with $\pt>20\GeV$, and 3.5 (1.2)\% with $10<\pt<20\GeV$.
The correction factors have been validated by comparing observed data and simulated \ttbar samples in $\Pepm\PGmmp$ events with at least one medium \PQb jet. Good agreement is observed within the assigned uncertainties, supporting the applicability of these correction factors for a phase space with a larger jet multiplicity.
The electron energy scale and resolution are calibrated using $\PZ\to\Pe\Pe$ events~\cite{CMS:EGM-17-001}, and muon momenta are corrected following the Rochester procedure~\cite{CMS:MUO-16-001}; both are propagated to \ptmiss as shape uncertainties.

The efficiency of \TAU identification using the \textsc{DeepTau} algorithm is measured with the tag-and-probe method in $\PZ\to\PGt\PGt$ events~\cite{TAU-20-001}. Correction factors are derived for prompt \TAU candidates and for electrons and muons misidentified as \TAU, and applied to simulated events.
The \TAU energy scale is corrected in simulation as a function of the \TAU decay mode, with uncertainties of 1.2--2.0\% depending on the decay mode and 3\% for \TAU candidates with $\pt > 170\GeV$, uncorrelated across decay modes and data-taking years. The energy scales for electrons and muons misidentified as \TAU carry uncertainties of 3 and 1\%, respectively. All \TAU energy scale variations are propagated to \ptmiss.

The leptonic trigger efficiency is measured by selecting events with two or three leptons in an unbiased data sample, collected with triggers on \ptmiss or hadronic activity, and corrections are derived to match the efficiency in simulation to that in data.
A rate uncertainty of 3\% is assigned to cover residual differences, and the statistical uncertainties in the efficiency measurement are propagated as shape uncertainties.
Special correction factors are applied to account for a gradual shift in the timing of the ECAL inputs to the first-level trigger, which caused a specific trigger inefficiency during the 2016 and 2017 data-taking periods~\cite{CMS:TRG-17-001}.

In the \otauzl and \otauol channels, the efficiency of the hadronic triggers is measured using a data sample collected with a single-muon trigger, and is evaluated as a function of \Nbjets, \HT, and \sixjet. The primary source of uncertainty in this measurement is the statistical uncertainty, which arises from the finite size of the data set used to determine the efficiency. No additional systematic uncertainty is assigned.

The JES and JER uncertainties are taken into account by applying variations to the energy of the reconstructed jets in simulated events, considering various uncertainty sources split between the detector regions and data-taking years~\cite{CMS:JME-13-004}.
The JES variations, as well as an additional variation to account for uncertainty contributions from unclustered PF objects~\cite{CMS:JME-17-001}, are also propagated to \ptmiss.
Corrections are applied to simulated events to match the shape of the \DeepJet discriminant in simulation to that in data, and uncertainties in the correction factors are evaluated separately for heavy-flavor and light jets~\cite{CMS:BTV-16-002}.

The estimation of the nonprompt-lepton and nonprompt-\TAU backgrounds relies on the tight-to-loose ratio method described in Section~\ref{sec:background}. For nonprompt leptons, a rate uncertainty of 30\% is assigned to account for potential bias in the method. For nonprompt-\TAU backgrounds, the statistical uncertainties in the measured misidentification rates are propagated to the BDT discriminant.

Rate uncertainties are assigned to the cross section normalizations of all signal and background processes modeled with MC simulation. The \tttt production is normalized to \xsecpred with a rate uncertainty of 10\%~\cite{vanBeekveld:2022hty}.
For \ttX processes (\ttZ, \ttW, and \ttH), rate uncertainties of 11.9, 10.2, and 8.4\% are assigned, respectively, covering the scale and PDF uncertainties in the predictions used for their normalization~\cite{Frederix:2021agh,Kulesza:2020nfh}. For \ttbar, a rate uncertainty of 5\% is assigned based on the latest theoretical calculation.
For \ttbb, a normalization scale factor of $1.19 \pm 0.13$ measured in the CMS \ttH analysis~\cite{CMS:2025ttHbb} is applied as a prior constraint.
Single top quark and \Wjets processes are assigned rate uncertainties of 20 and 10\%, respectively, and a 20\% rate uncertainty is applied to all minor backgrounds.

Theoretical uncertainties in the ME and parton shower MC modeling (referred to in the following as ``modeling uncertainties'') are considered for the signal predictions, as well as for all simulated background predictions.
The choices of the renormalization and factorization scales in the ME calculations are assessed by individual and simultaneous variations up and down by a factor of 2 (excluding the two extreme variations)~\cite{EXT:TtbarSystematic-2004}, and evaluating the envelope of the six obtained variations in the fitted distributions.
This is done independently for each simulated signal and background process.
The limited knowledge of the proton PDFs is taken into account using NNPDF replicas~\cite{EXT:NNPDF-2017} and applying the procedure described in Ref.~\cite{Butterworth:2015oua}, resulting in 100 individual variations that are evaluated simultaneously for all processes.
For the choice of the renormalization scale for QCD emissions in initial-state (final-state) radiation in the parton shower simulation, individual variations by a factor of 2 up and down are considered, separately (simultaneously) for the considered processes.
The variations associated with the modeling uncertainties generally affect the overall normalization, the simulated acceptance, and the shapes of the fitted distributions.
Since background normalization uncertainties are assigned separately to the cross section,
the impact on the overall normalization of each process before any selection from these variations is removed.

\section{Results}
\label{sec:results}

The results of this analysis are presented in two parts: the measurement of the \tttt production cross section, and the search for VLL pairs in the context of the 4321 model. The \tttt measurement is based on a maximum likelihood fit to the BDT discriminant distributions in the SRs of the three channels: \otauzl, \otauol, and \otautl. For the VLL search, the same fit is extended to additionally include the BDT discriminant distributions in selected CRs. For the \tttt measurement, the compatibility of the observed data with the background-only hypothesis is tested and, assuming SM \tttt production, the production cross section is measured. For the VLL search, the observed data are compared to the predictions including both SM backgrounds (where \tttt is treated as a background process) and potential VLL signal contributions, with exclusion limits set on the VLL mass.

Hypothesis testing is conducted using a test statistic, $\testst=-2\ln\big(\likeli(\sigstr,\nuisanHatR)/\likeli(\sigstrHat,\nuisanHat)\big)$, constructed from the likelihood ratio of the product of Poisson distributions. The parameters \sigstrHat and \nuisanHat simultaneously maximize the likelihood (\likeli), while \nuisanHatR maximizes \likeli for a fixed signal strength \sigstr. For the \tttt significance, the test statistic is evaluated at $\sigstr = 0$ with \sigstrHat restricted to nonnegative values; for the VLL search, upper limits on the signal strength at each mass hypothesis are set with the \CLs criterion using the one-sided form of the test statistic. Both follow the asymptotic approximation~\cite{CMS:NOTE-2011-005, EXT:Asymptotic-2011}. Systematic uncertainties are incorporated as nuisance parameters $\theta$ in the test statistic, whereas statistical uncertainties are managed through a single nuisance parameter in each bin for all processes~\cite{Barlow:1993dm, Conway:2011in}.

\begin{figure}[!ph]
    \centering
    \includegraphics[width=.42\textwidth]{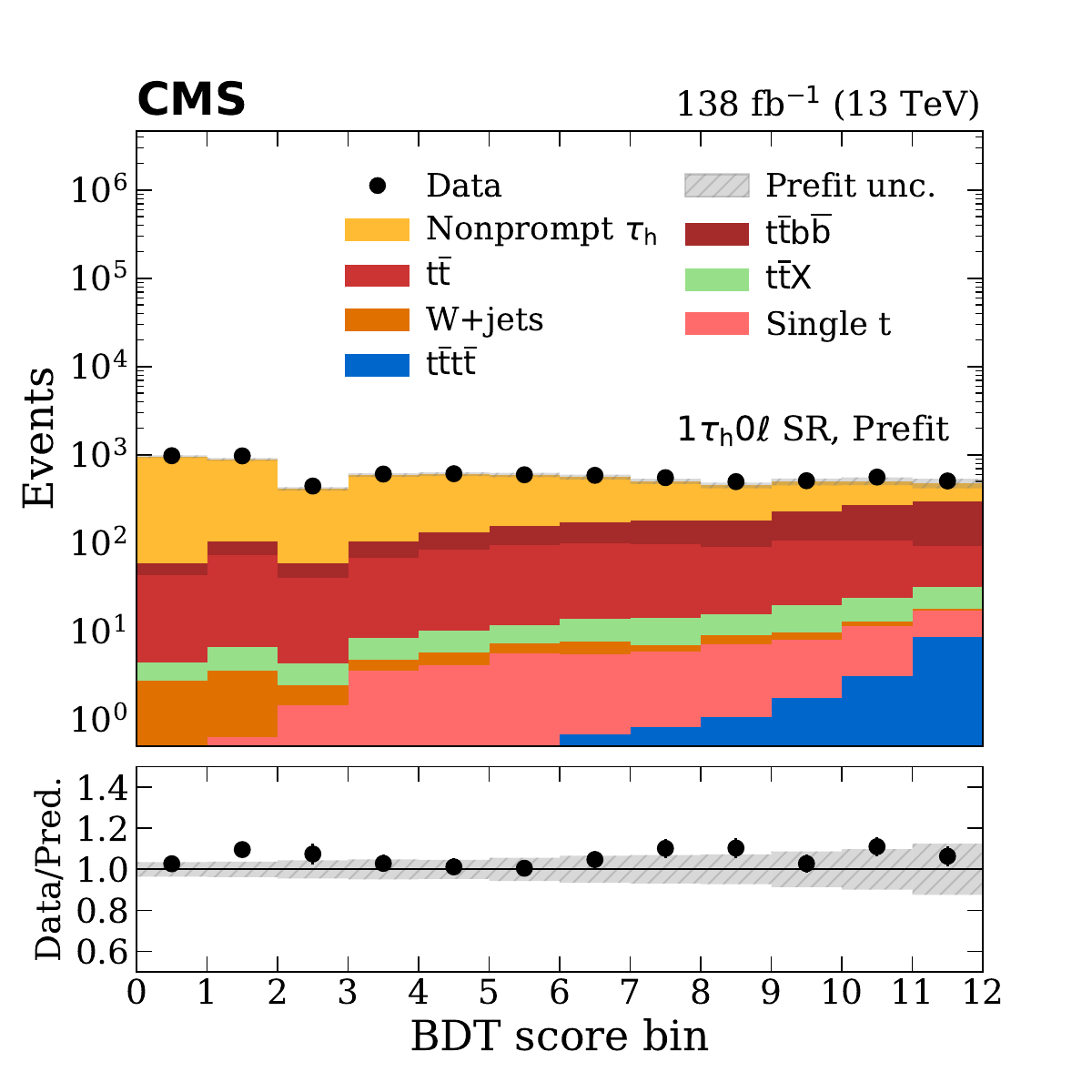}
    \includegraphics[width=.42\textwidth]{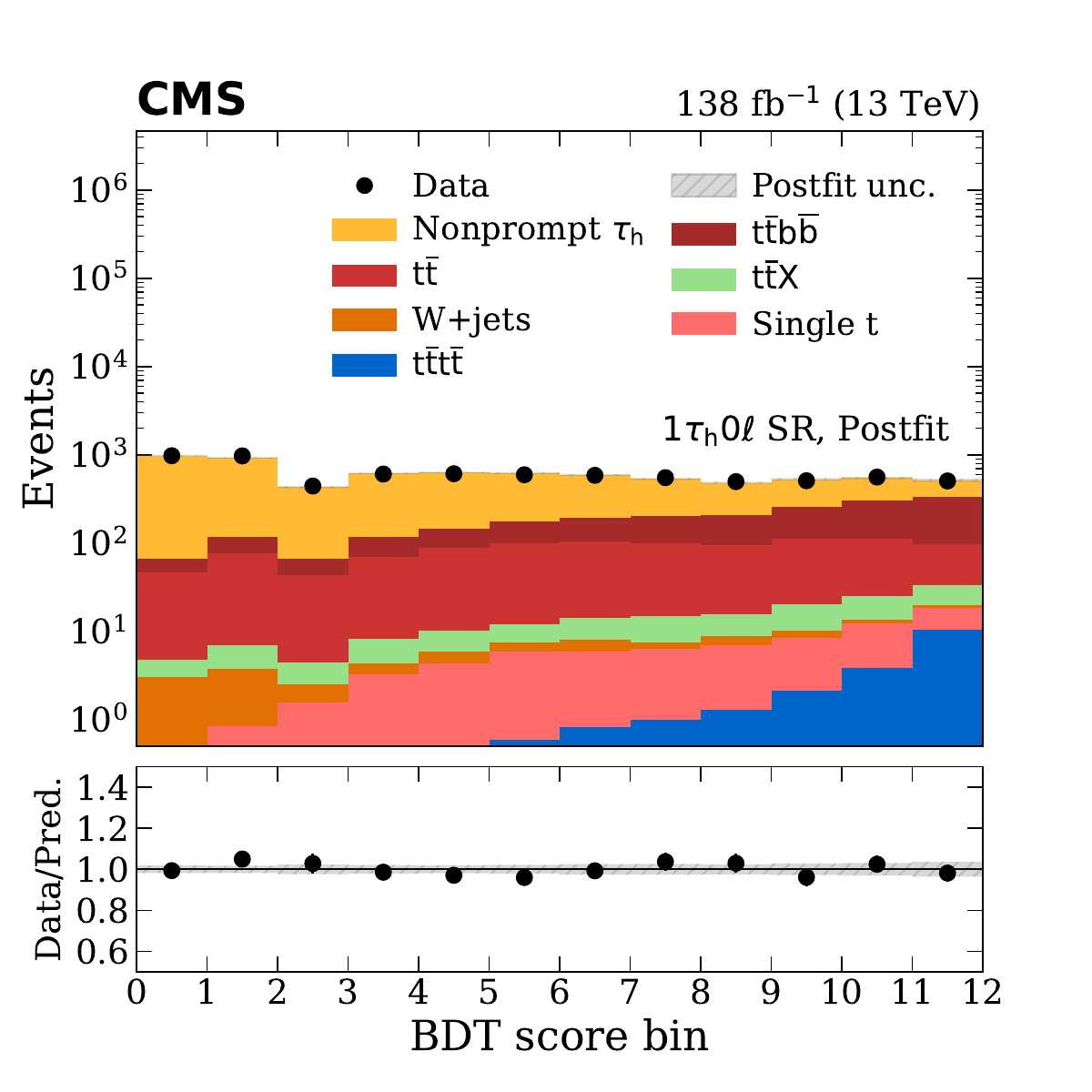}\\
    \includegraphics[width=.42\textwidth]{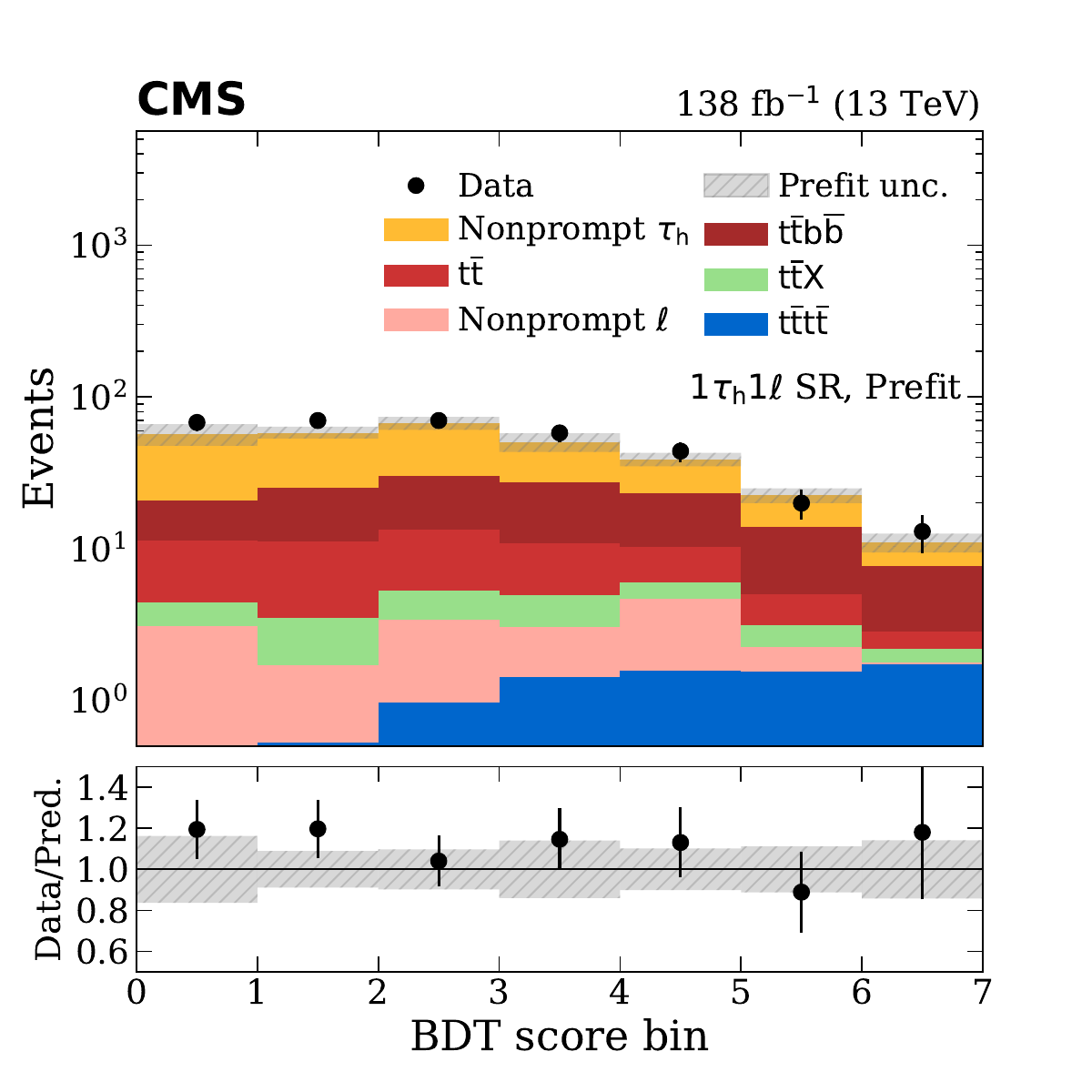}
    \includegraphics[width=.42\textwidth]{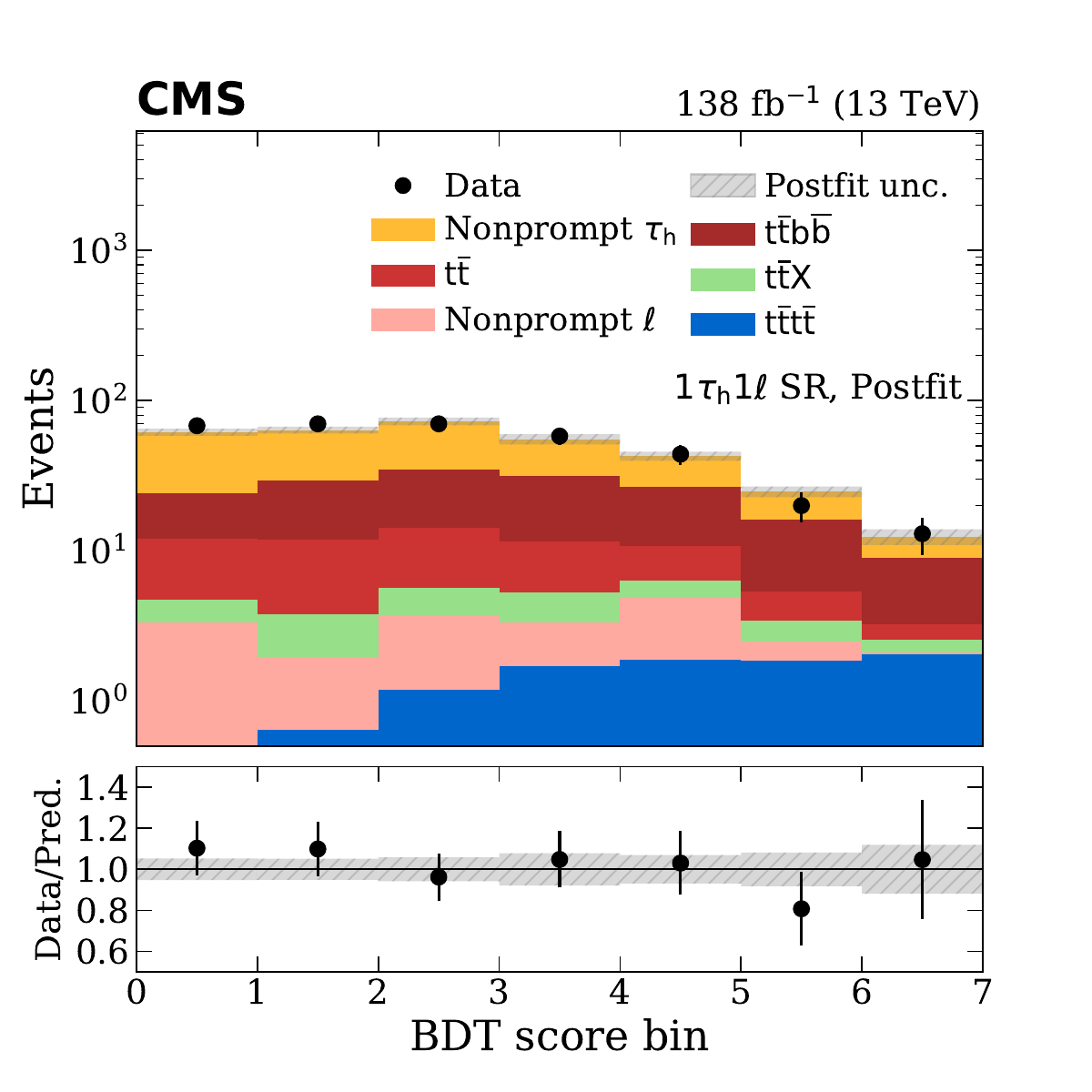}\\
    \includegraphics[width=.42\textwidth]{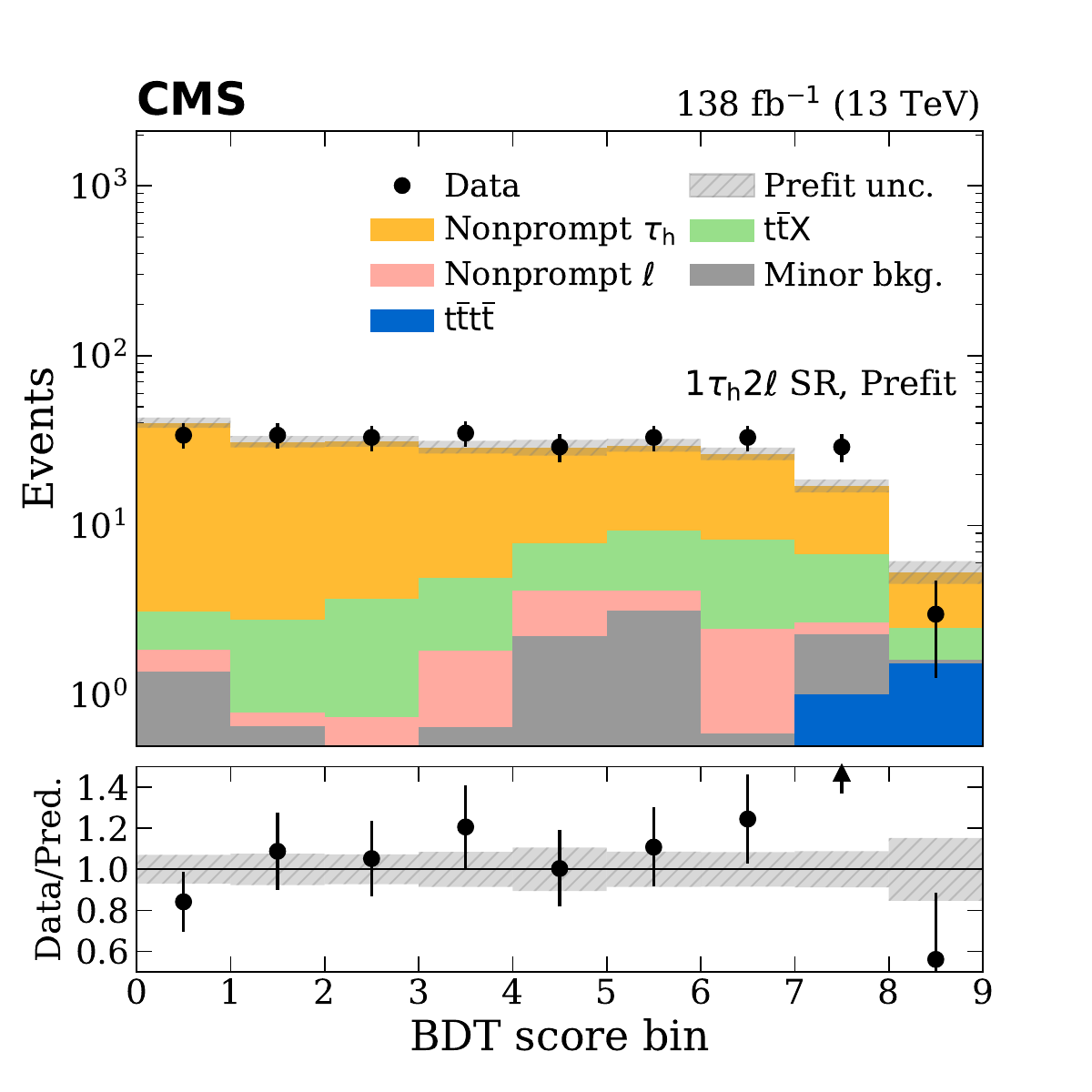}
    \includegraphics[width=.42\textwidth]{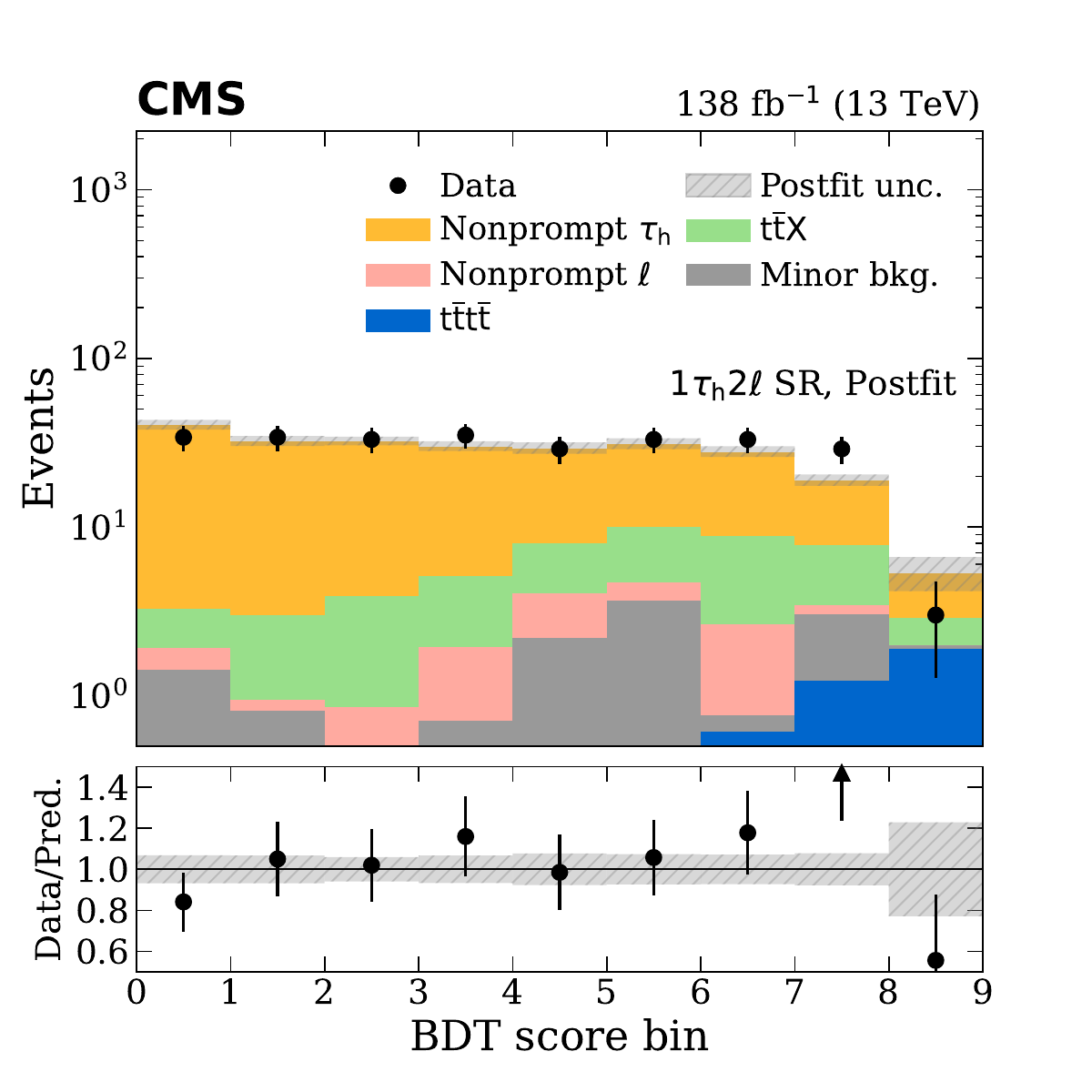}
\caption{Binned BDT discriminant distributions in the three SRs of the \tttt production measurement: \otauzlSR (top), \otauolSR (middle), and \otautlSR (bottom). Bins are ordered by increasing signal purity. Points show the observed data; the stacked histograms show the background and \tttt signal yields before (left) and after (right) the fit, with the light grey bands indicating the total prefit (postfit) uncertainty. An arrow in a lower panel indicates a data-to-prediction ratio outside the displayed range.}
    \label{fig:BDT_tttt}
\end{figure}

\begin{figure}[!th]
    \centering
        \includegraphics[width=.9\textwidth]{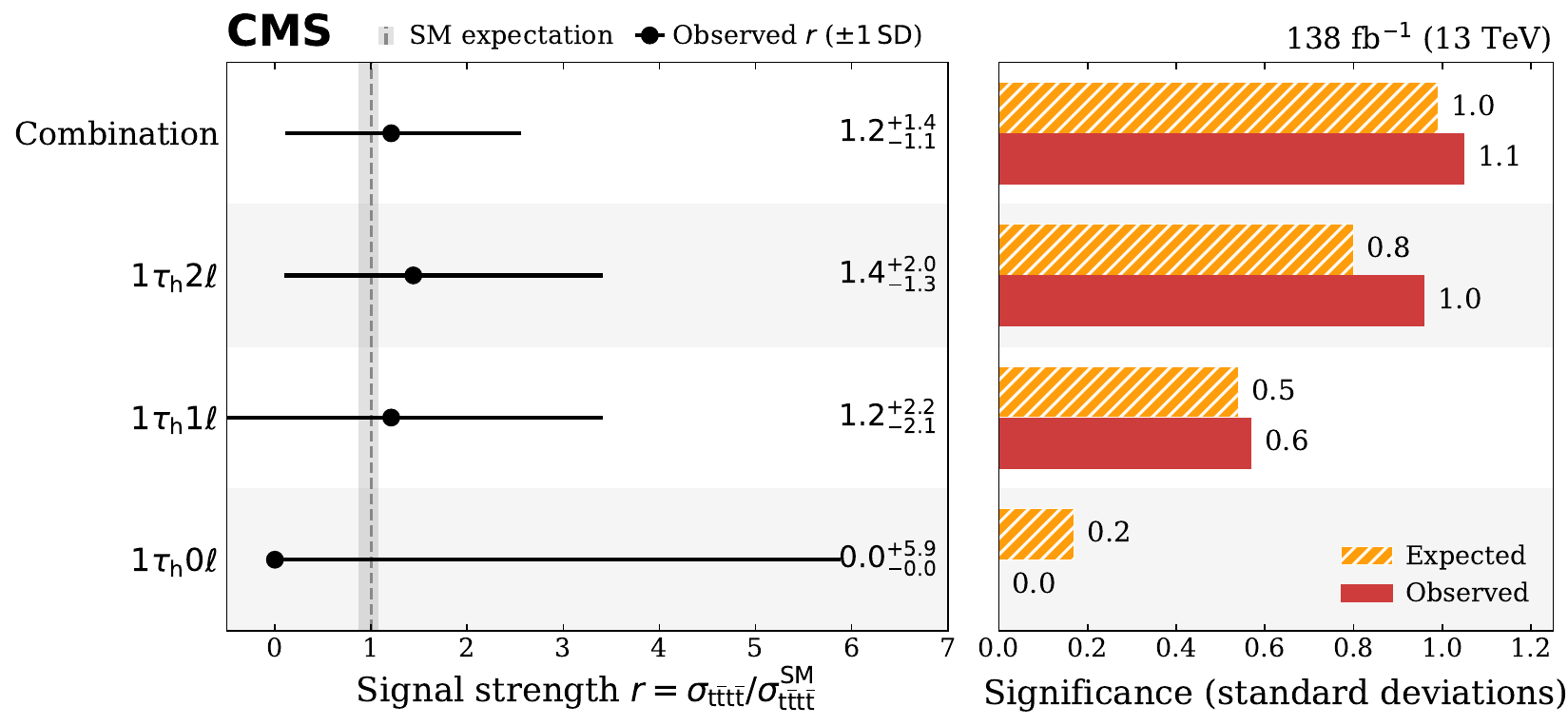}
    \caption{Results of the \tttt production measurement for the individual channels (\otauzl, \otauol, and \otautl) and their combination. The left panel shows the observed signal strength $r = \sigma_{\tttt}/\sigma^{\text{SM}}_{\tttt}$ with $\pm 1$ SD uncertainties, compared with the SM expectation (dashed line). The light grey band shows the theoretical uncertainty in the SM prediction. The right panel shows the observed and expected significances for rejecting the background-only hypothesis.}
    \label{fig:significance}
\end{figure}

For the \tttt production measurement, the BDT discriminant distributions in the three SRs are used to extract the results. The prefit and postfit distributions, shown in Fig.~\ref{fig:BDT_tttt}, demonstrate good agreement between the observed data and the predicted background-plus-signal model. A binned maximum likelihood fit is performed simultaneously across all three channels, with the signal strength treated as a free parameter. The observed (expected) significance for testing against the background-only hypothesis is \sigObs (\sigExpected) SDs, with the significance of each channel shown in Fig.~\ref{fig:significance}.
From the fitted signal strength, the production cross section of four top quarks is measured to be
\begin{equation}
   \sigma(\tttt) = \fourTopCrossSec = \ttttCrossSecTotal.
\end{equation}
The measured cross section is consistent with the SM prediction of \xsecpred within uncertainties.
The total uncertainty in the measurement is dominated by the statistical uncertainty, which contributes approximately 60\% to the total uncertainty, while systematic uncertainties account for the remaining 40\%. The leading systematic uncertainties arise from the renormalization scale of the \ttbb process, \PQb tagging shape corrections, jet energy scale, and initial-state radiation modeling.
Among these, the \ttbb renormalization scale and \PQb tagging corrections have the largest impact, reflecting the importance of accurate heavy-flavor modeling in this analysis. These uncertainties will benefit from larger data sets in future LHC runs and improved theoretical calculations.

Although the observed significance remains modest, the expected sensitivity of the \TAU channel (\sigExpected SDs) is comparable to that in the SL/2LOS (1.2/0.8 SDs) and exceeds that of the FH (0.4 SDs) channel.

Having shown the capability of the \tttt production measurement in the \TAU channel,
the same \TAU phase space is further leveraged to search for VLL pair production in the context of the 4321 model.
As discussed in Section~\ref{sec:introduction}, the VLL decay topology closely resembles that of \tttt production, with both processes characterized by high jet and \PQb jet multiplicities along with a \TAU. This similarity makes the \TAU channel well suited for VLL searches. In this search, the SM processes including \tttt production are treated as backgrounds, and the observed data are tested against the hypothesis of VLL pair production at various mass points.

\begin{figure}[!ph]
    \centering
        \includegraphics[width=.41\textwidth]{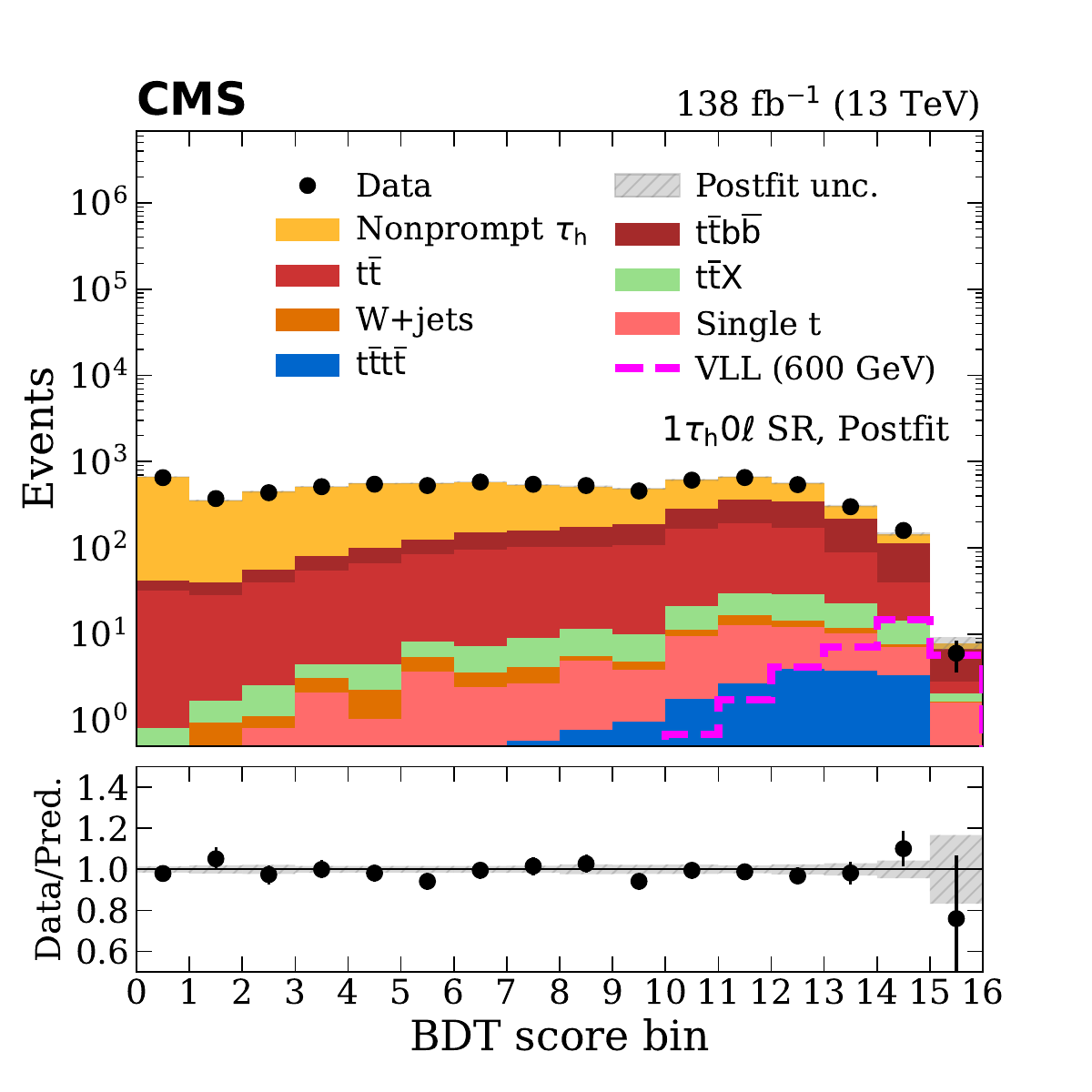}
        \includegraphics[width=.41\textwidth]{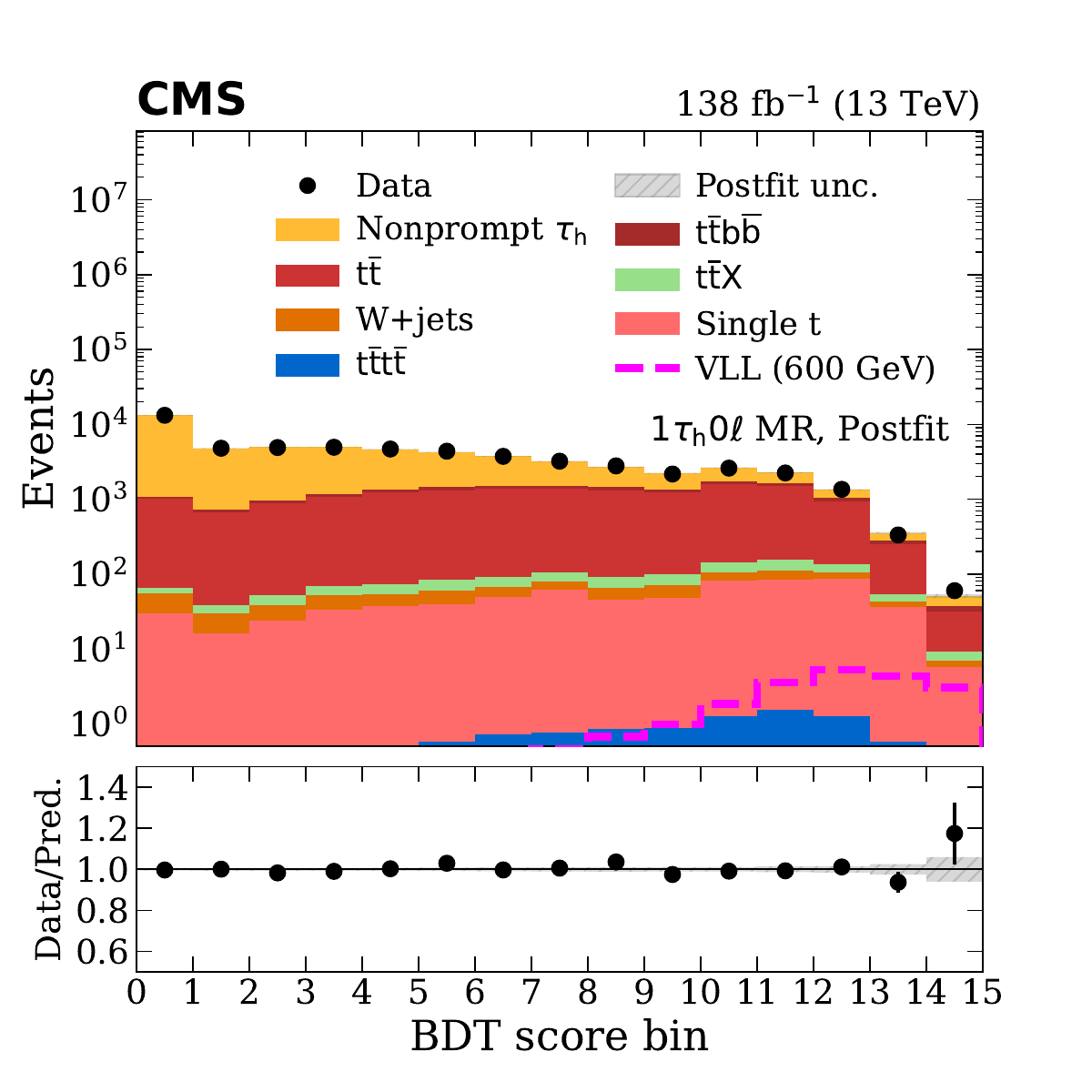}\\
        \includegraphics[width=.41\textwidth]{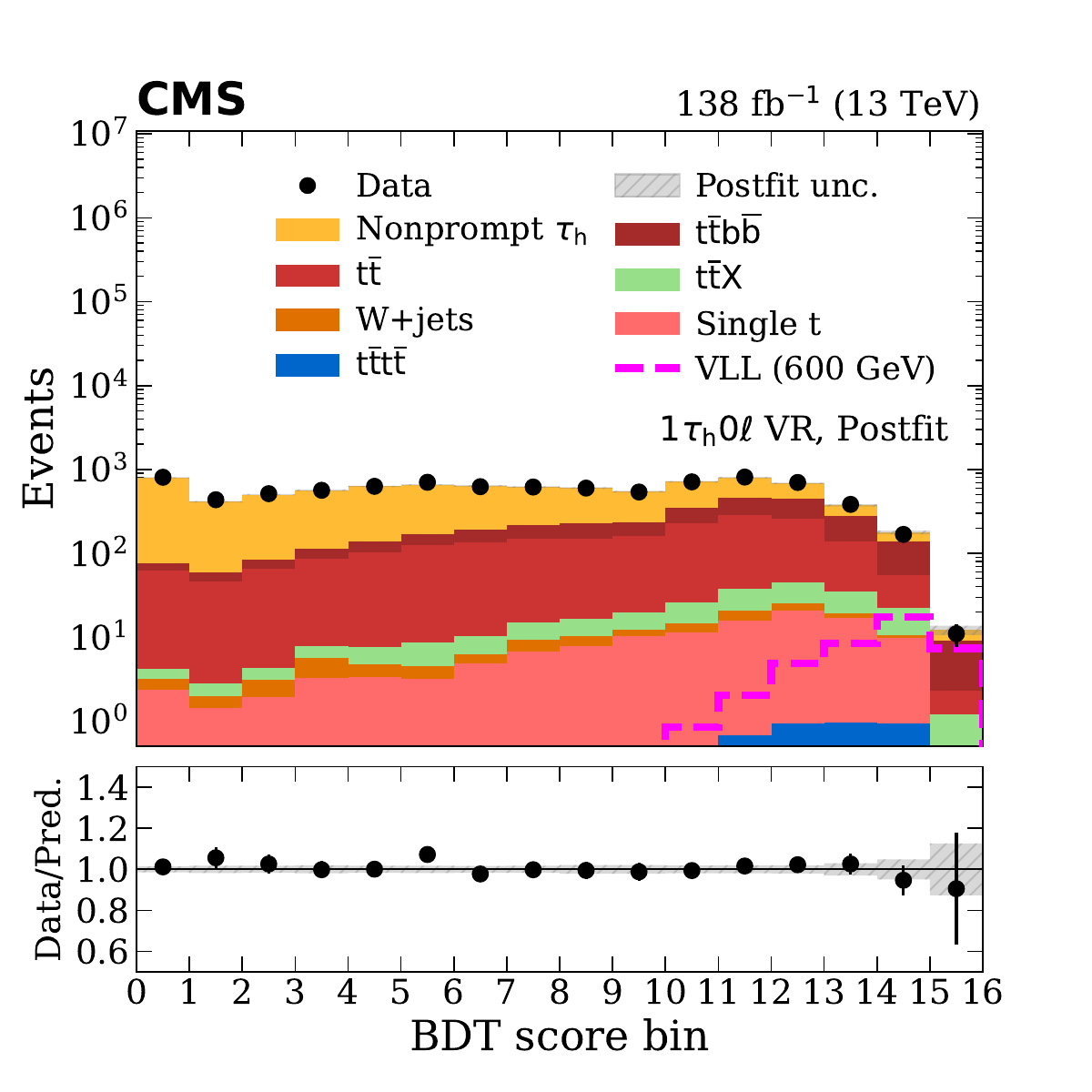}
        \includegraphics[width=.41\textwidth]{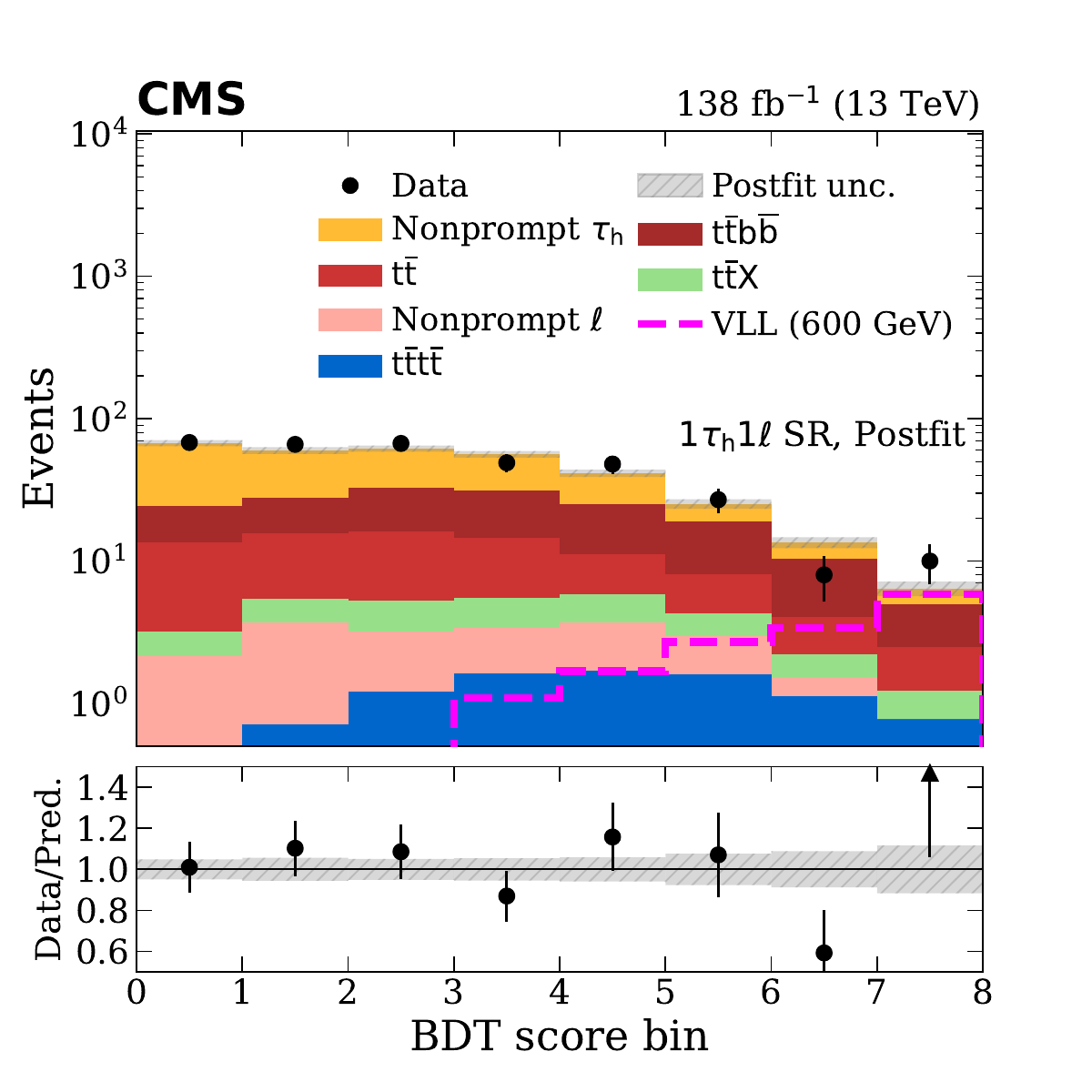}\\
        \includegraphics[width=.41\textwidth]{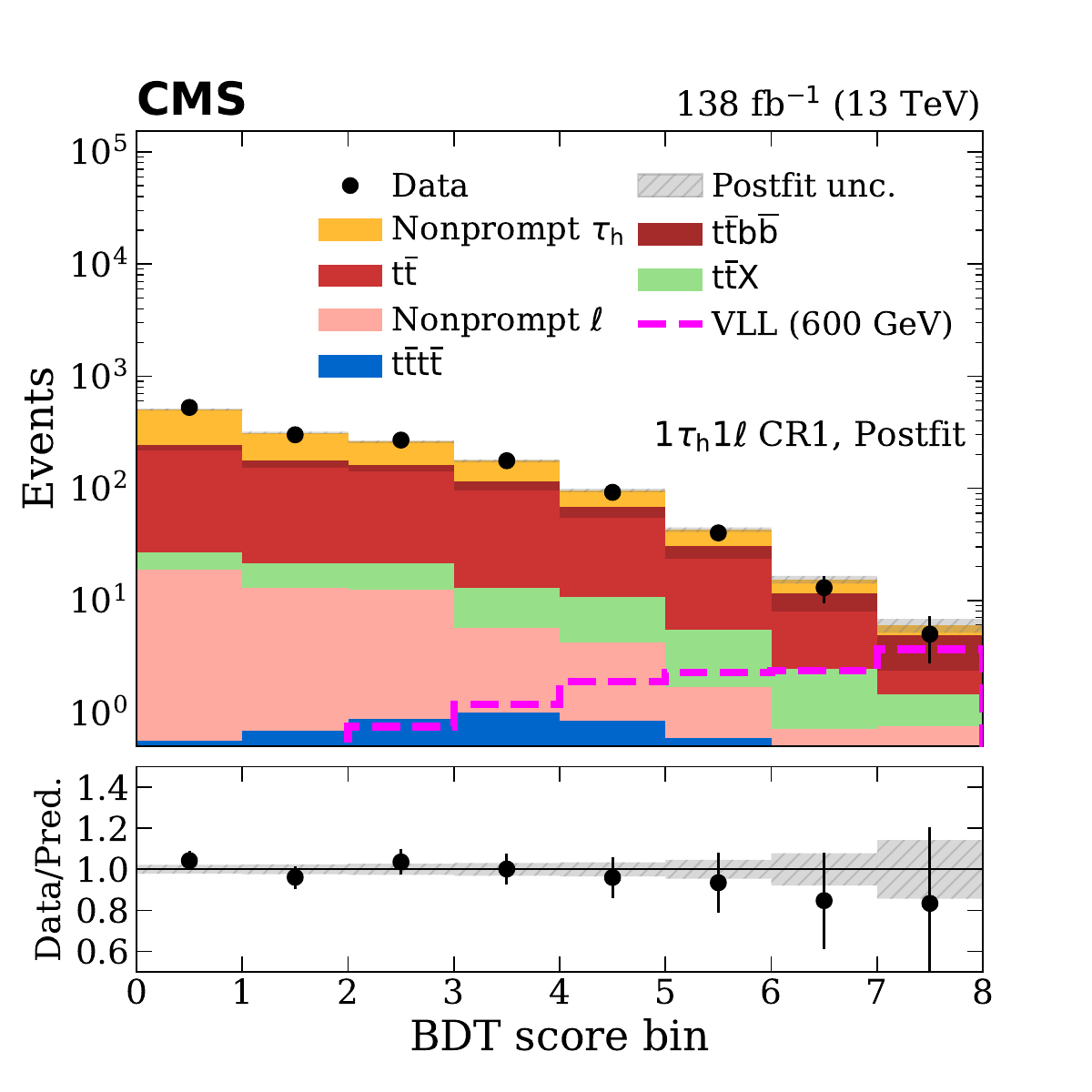}
        \includegraphics[width=.41\textwidth]{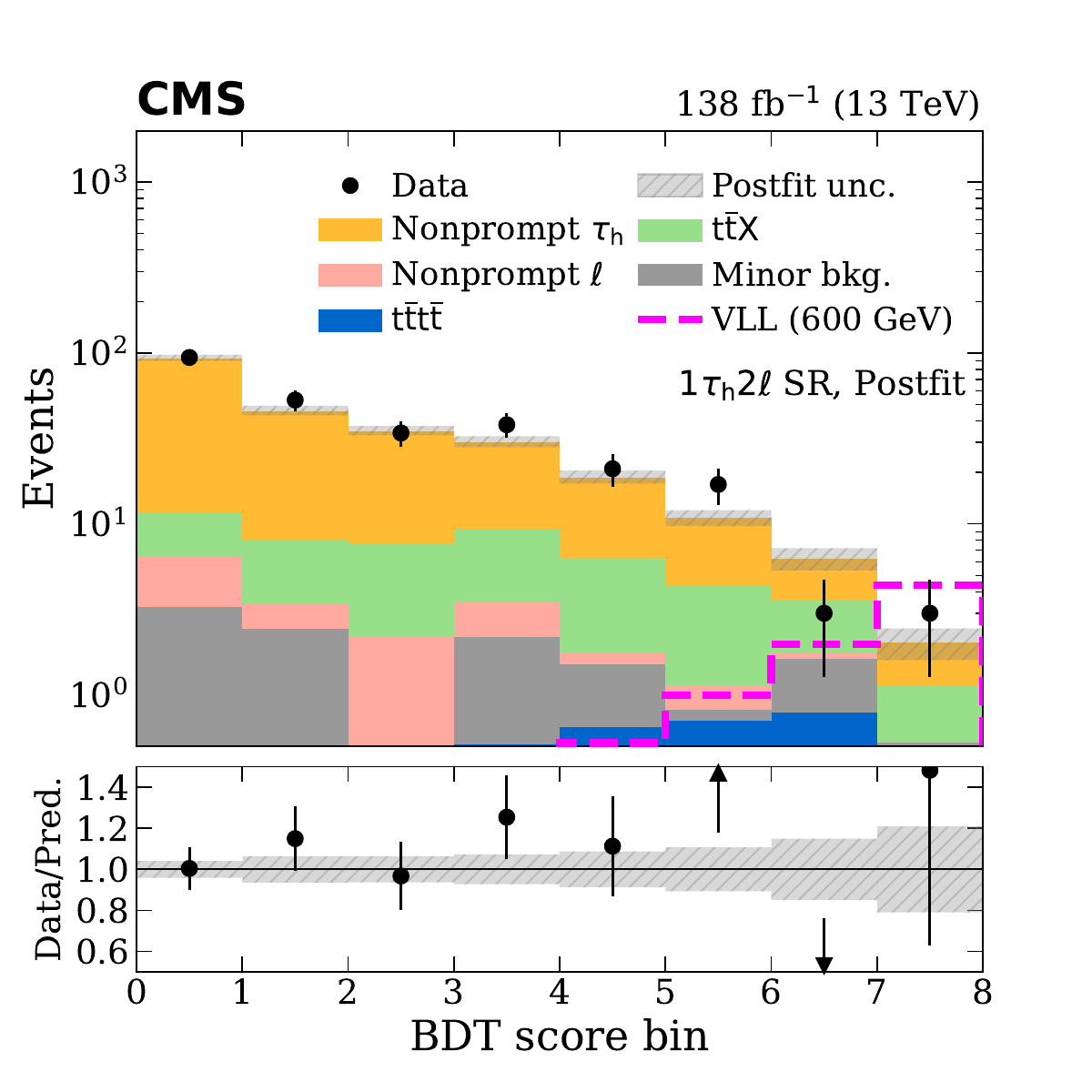}
    \caption{%
Postfit (background-only) BDT discriminant distributions for the VLL search at $m_{\mathrm{VLL}} = 600\GeV$, in all regions used to extract the mass limit, across the \otauzl (top and middle-left), \otauol (middle-right and bottom-left), and \otautl (bottom-right) channels. The stacked histograms show the SM background yields after the background-only fit; the expected VLL signal, normalized to the 4321 model cross section, is overlaid as a magenta line. The light grey bands indicate the total postfit uncertainty. An arrow in a lower panel indicates a data-to-prediction ratio outside the displayed range.
    }
    \label{fig:BDT_VLL}
\end{figure}

\begin{figure}[!th]
    \centering
        \includegraphics[width=.7\textwidth]{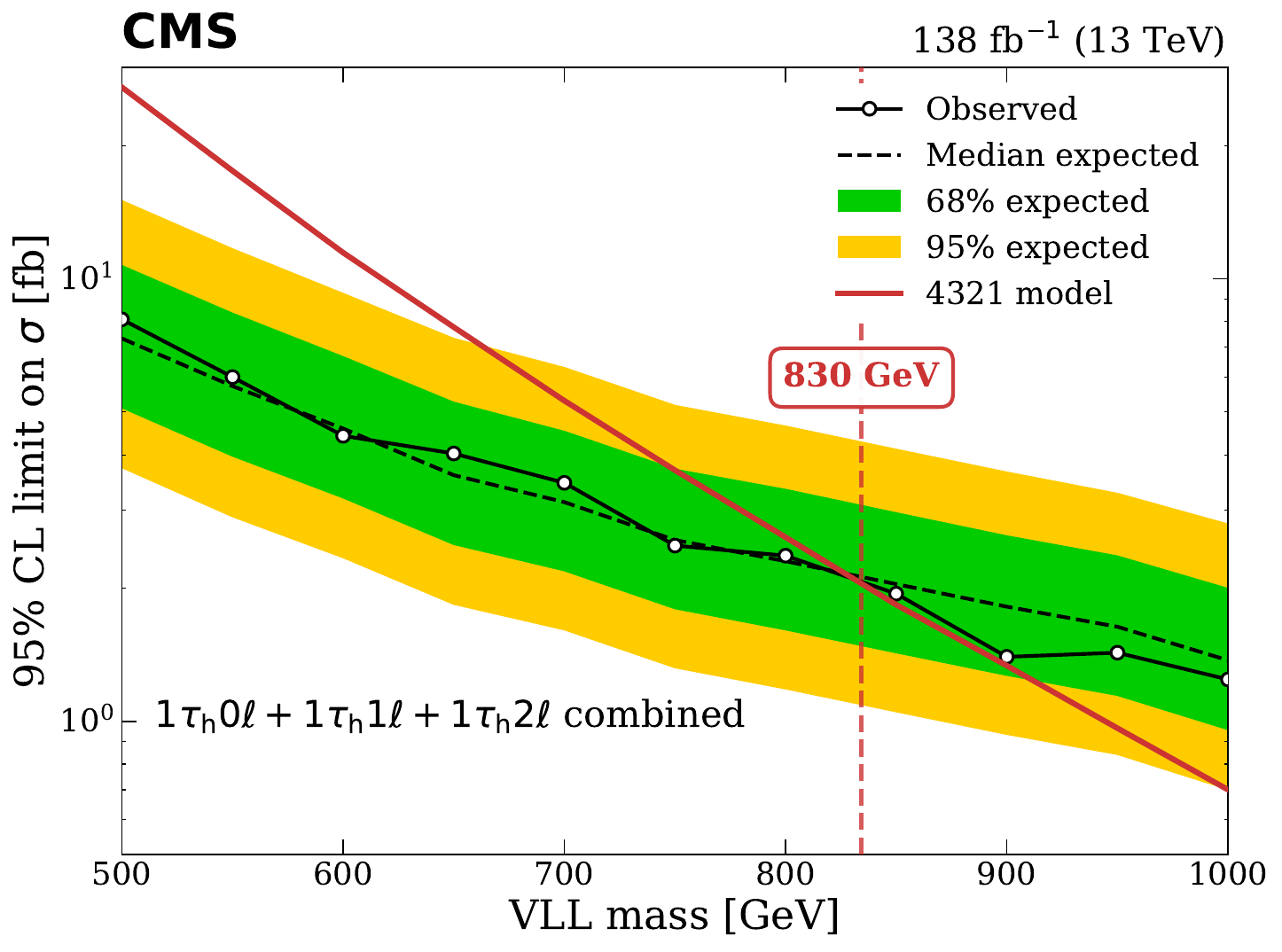}
       \caption{Observed and expected 95\% confidence level upper limits on the VLL pair production cross section as a function of the VLL mass in the context of the 4321 model. The solid black line shows the observed limit, whereas the dashed black line shows the expected limit. The green and yellow bands represent the $\pm1\sigma$ and $\pm2\sigma$ uncertainty ranges on the expected limit. The red line shows the theoretical prediction for VLL pair production.}
       \label{fig:limit}
\end{figure}

For the VLL search, dedicated BDT discriminants are trained separately for each VLL mass hypothesis, ranging from 500 to 1000\GeV in 50\GeV steps. Unlike the \tttt measurement, which fits only the SRs, the VLL search includes both SRs and CRs in the maximum likelihood fit to maximize sensitivity: the \otauzl channel includes \otauzlSR, \otauzlMR, and \otauzlVR; the \otauol channel includes \otauolSR and \otauolCR; and the \otautl channel includes \otautlSR, with \otautlCR excluded because of its low sensitivity. The BDT discriminant distributions for the VLL mass hypothesis of 600\GeV, shown in Fig.~\ref{fig:BDT_VLL}, demonstrate good agreement between the observed data and the SM background prediction. A binned maximum likelihood fit to these distributions reveals no significant excess attributable to VLL pair production. At 95\% confidence level, the observed (expected) lower limits on the VLL mass are 770 (750)\GeV in the \otauzl channel, 650 (660)\GeV in the \otauol channel, and 600 (630)\GeV in the \otautl channel.
A simultaneous fit of all three channels yields an observed (expected) lower limit on the VLL mass of \limitObs (\limitExp)\GeV, as shown in Fig.~\ref{fig:limit}. This result improves upon the previous CMS all-hadronic search~\cite{VLL_4321_hadronic}, which observed a 2.8 SD excess at 600\GeV and set no exclusion limit, and it provides the first constraints on VLL pair production in final states containing electrons and muons.
The present analysis does not support the previously reported excess and establishes exclusion limits in complementary final states.

\section{Summary}
\label{sec:summary}

A study of four top quark (\tttt) production and a search for vector-like lepton (VLL) pairs in the context of the 4321 model using proton-proton collision data at \sqrts, corresponding to an integrated luminosity of 138\fbinv, has been presented. The analysis uses final states with one hadronically decaying tau lepton and zero, one, or two additional electrons or muons, representing the first exploration of \tttt production in these topologies.

The \tttt production cross section is measured to be \ttttCrossSecTotal, consistent with the prediction from the standard model (SM). An observed (expected) significance of \sigObs (\sigExpected) standard deviations (SDs) is obtained for the signal with respect to the background-only hypothesis, demonstrating that final states with hadronically decaying tau leptons provide complementary sensitivity to \tttt production.
The VLL search finds no significant excess, and observed (expected) lower limits of \limitObs (\limitExp)\GeV are set on the VLL mass at 95\% confidence level. The mild excess reported across the probed mass range by the CMS all-hadronic search~\cite{VLL_4321_hadronic}, reaching 2.8 SD locally at 600\GeV, is thus not observed in final states containing electrons or muons, consistent with the ATLAS result~\cite{ATLAS:2025vll}. This is the first search for VLL pairs in the 4321 model in final states containing electrons and muons, complementing the hadronic searches by CMS and ATLAS.
\begin{acknowledgments}
We congratulate our colleagues in the CERN accelerator departments for the excellent performance of the LHC and thank the technical and administrative staffs at CERN and at other CMS institutes for their contributions to the success of the CMS effort. In addition, we gratefully acknowledge the computing centers and personnel of the Worldwide LHC Computing Grid and other centers for delivering so effectively the computing infrastructure essential to our analyses. Finally, we acknowledge the enduring support for the construction and operation of the LHC, the CMS detector, and the supporting computing infrastructure provided by the following funding agencies: SC (Armenia), BMFWF and FWF (Austria); FNRS and FWO (Belgium); CNPq, CAPES, FAPERJ, FAPERGS, and FAPESP (Brazil); MES and BNSF (Bulgaria); CERN; CAS, MoST, and NSFC (China); MINCIENCIAS (Colombia); MSES and CSF (Croatia); RIF (Cyprus); SENESCYT (Ecuador); ERC PRG and PSG, TARISTU24-TK10 and MoER TK202 (Estonia); Academy of Finland, MEC, and HIP (Finland); CEA and CNRS/IN2P3 (France); SRNSF (Georgia); BMFTR, DFG, and HGF (Germany); GSRI (Greece); MATE and NKFIH (Hungary); DAE and DST (India); IPM (Iran); SFI (Ireland); INFN (Italy); MSIT and NRF (Republic of Korea); MES (Latvia); LMTLT (Lithuania); MOE and UM (Malaysia); BUAP, CINVESTAV, CONACYT, LNS, SEP, and UASLP-FAI (Mexico); MOS (Montenegro); MBIE (New Zealand); PAEC (Pakistan); MSHE, NSC, and NAWA (Poland); FCT (Portugal); MESTD (Serbia); MICIU/AEI, PCTI, Comunidad de Madrid, and Xunta de Galicia (Spain); MOSTR (Sri Lanka); Swiss Funding Agencies (Switzerland); NSTC (Taiwan); MHESI (Thailand); TUBITAK and TENMAK (T\"{u}rkiye); NASU (Ukraine); STFC (United Kingdom); DOE and NSF (USA).

\begin{sloppypar}
\setlength\emergencystretch{\hsize}
\hyphenation{Rachada-pisek} Individuals have received support from the Marie-Curie programme and the European Research Council and Horizon 2020 Grant, contract Nos.\ 675440, 724704, 752730, 758316, 765710, 824093, 101115353, 101002207, 101001205, and COST Action CA16108 (European Union); the Leventis Foundation; the Alfred P.\ Sloan Foundation; the Alexander von Humboldt Foundation; the Science Committee, project no. 22rl-037 (Armenia); the Fonds pour la Formation \`a la Recherche dans l'Industrie et dans l'Agriculture (FRIA) and Fonds voor Wetenschappelijk Onderzoek contract No. 1228724N (Belgium); the Beijing Municipal Science \& Technology Commission, No. Z191100007219010, the Fundamental Research Funds for the Central Universities, the Ministry of Science and Technology of China under Grant No. 2023YFA1605804, the Natural Science Foundation of China under Grant No. 12535004, and USTC Research Funds of the Double First-Class Initiative No.\ YD2030002017 (China); the Ministry of Education, Youth and Sports (MEYS) of the Czech Republic; the Shota Rustaveli National Science Foundation (Georgia); the Deutsche Forschungsgemeinschaft (DFG), among others, under Germany's Excellence Strategy -- EXC 2121 ``Quantum Universe" -- 390833306, and under project number 400140256 - GRK2497; the Hellenic Foundation for Research and Innovation (HFRI), Project Number 2288 (Greece); the Hungarian Academy of Sciences, the New National Excellence Program - \'UNKP, the NKFIH research grants K 131991, K 138136, K 143460, K 143477, K 147557, K 146913, K 146914, K 147048, TKP2021-NKTA-64, 2026-4.1.1-MISSZI\'{O}K-2026-00005 and 2025-1.1.5-NEMZ\_KI-2025-00004, and MATE KKP and KKPCs Research Excellence and Flagship Research Groups grants (Hungary); the Council of Science and Industrial Research, India; ICSC -- National Research Center for High Performance Computing, Big Data and Quantum Computing, FAIR -- Future Artificial Intelligence Research, funded by the NextGenerationEU program, and the Italian Ministry of University and Research (MUR) under Bando PRIN 2022 -- CUP I53C24002390006, PRIN PRIMULA 2022RBYK7T, and the ``Dipartimento di Eccellenza" program (2023-2027) at the Department of Physics of the University of Pisa (CUP I57G22000720004) (Italy); the Ministry of Science and Higher Education, project no. 2022/WK/14, and the National Science Center, contracts Opus 2021/41/B/ST2/01369, 2021/43/B/ST2/01552, 2023/49/B/ST2/03273, and the NAWA contract BPN/PPO/2021/1/00011 (Poland); the Funda\c{c}\~ao para a Ci\^encia e a Tecnologia (Portugal); the National Priorities Research Program by Qatar National Research Fund; MICIU/AEI/10.13039/501100011033, ERDF/EU, ``European Union NextGenerationEU/PRTR'', grants ``Excelencia Mar\'{\i}a de Maeztu'' CEX2025-001620-M and CEX2023-001318-M, projects PID2022-142604OB-C21, PID2022-139519OB-C21, PID2023-147706NB-I00, PID2023-148896NB-I00, PID2023-146983NB-I00, PID2023-147115NB-I00, PID2023-148418NB-C41, PID2023-148418NB-C42, PID2023-148418NB-C43, PID2023-148418NB-C44, PID2024-158190NB-C22, PID2025-175065OB-C21, PID2025-168758OB-I00, PCI2024-155040-2, PCI2024-155032-2, PCI2024-155030-2, PCI2024-155090-2, PCI2024-155026-2, RYC2021-033305-I, RYC2024-048719-I, RYC2024-048318-I, CNS2023-144781, CNS2024-154769, Comunidad de Madrid (grants 2023-T1/COM-29356 and 2022-T1/IND-23859), Plan de Ciencia, Tecnolog\'{\i}a e Innovaci\'on de Asturias, and Xunta de Galicia (CIGUS Network of Research Centers project ED431B 2026/17), Spain; the Chulalongkorn Academic into Its 2nd Century Project Advancement Project, the National Science, Research and Innovation Fund program IND\_FF\_68\_369\_2300\_097, and the Program Management Unit for Human Resources \& Institutional Development, Research and Innovation, grant B39G680009 (Thailand); the Eric \& Wendy Schmidt Fund for Strategic Innovation through the CERN Next Generation Triggers project under grant agreement number SIF-2023-004; the Kavli Foundation; the Nvidia Corporation; the SuperMicro Corporation; the Welch Foundation, contract C-1845; and the Weston Havens Foundation (USA).
\end{sloppypar}
\end{acknowledgments}\section*{Data availability} Release and preservation of data used by the CMS Collaboration as the basis for publications is guided by the  \href{https://doi.org/10.7483/OPENDATA.CMS.1BNU.8V1W}{CMS data preservation, re-use and open access policy}.

\bibliography{auto_generated}
\cleardoublepage \appendix\section{The CMS Collaboration \label{app:collab}}\begin{sloppypar}\hyphenpenalty=5000\widowpenalty=500\clubpenalty=5000\cmsinstitute{Yerevan Physics Institute, Yerevan, Armenia}
{\tolerance=6000
A.~Gevorgyan\cmsorcid{0000-0003-2751-9489}, A.~Hayrapetyan, V.~Makarenko\cmsorcid{0000-0002-8406-8605}, A.~Tumasyan\cmsAuthorMark{1}\cmsorcid{0009-0000-0684-6742}
\par}
\cmsinstitute{Marietta Blau Institute for Particle Physics, Vienna, Austria}
{\tolerance=6000
W.~Adam\cmsorcid{0000-0001-9099-4341}, L.~Benato\cmsorcid{0000-0001-5135-7489}, T.~Bergauer\cmsorcid{0000-0002-5786-0293}, M.~Dragicevic\cmsorcid{0000-0003-1967-6783}, S.~Gundacker\cmsorcid{0000-0003-2087-3266}, A.K.~Guven\cmsorcid{0009-0004-5670-5138}, P.S.~Hussain\cmsorcid{0000-0002-4825-5278}, M.~Jeitler\cmsAuthorMark{2}\cmsorcid{0000-0002-5141-9560}, N.~Krammer\cmsorcid{0000-0002-0548-0985}, A.~Li\cmsorcid{0000-0002-4547-116X}, D.~Liko\cmsorcid{0000-0002-3380-473X}, M.~Matthewman, A.~Pfeiffer\cmsorcid{0000-0001-5328-448X}, J.~Schieck\cmsAuthorMark{2}\cmsorcid{0000-0002-1058-8093}, R.~Sch\"{o}fbeck\cmsAuthorMark{2}\cmsorcid{0000-0002-2332-8784}, M.~Shooshtari\cmsorcid{0009-0004-8882-4887}, M.~Sonawane\cmsorcid{0000-0003-0510-7010}, N.~Van~Den~Bossche\cmsorcid{0000-0003-2973-4991}, W.~Waltenberger\cmsorcid{0000-0002-6215-7228}, C.E.~Wulz\cmsAuthorMark{2}\cmsorcid{0000-0001-9226-5812}
% ...
\par}
$^{1}$Also at Yerevan State University, Yerevan, Armenia\\
$^{2}$Also at Technische Universit\"{a}t Wien, Vienna, Austria\\
% ...
\end{sloppypar}
\end{document}